\documentclass[journal=jacsat, manuscript=article, layout=twocolumn]{achemso}

\usepackage{fontsize}
\usepackage{derivative,bm}
\usepackage[version=4]{mhchem}
\usepackage{braket}
\usepackage{xcolor}
\usepackage{amsmath}
\usepackage{cancel}
\usepackage{mathtools}
\usepackage{comment}
\usepackage[normalem]{ulem}
\usepackage{dsfont}
\usepackage{hyperref}
\mciteErrorOnUnknownfalse

\newcommand{\id}{\mathds{1}}
\newcommand{\dd}{\text{d}}
\newcommand{\ii}{\text{i}}
\newcommand{\primedsum}[2]{\sideset{}{'}\sum_{#1}^{#2}}
\newcommand{\halfwidth}{3.33in}
\newcommand{\fullwidth}{7.00in}
\newcommand{\V}[2]{V_{#1}^{#2}}
\newcommand{\ampli}[2]{A_{#1 #2}}
\newcommand{\decay}[2]{B_{#1 #2}}

\newcommand{\fref}[1]{Fig.~\ref{#1}}
\newcommand{\eref}[1]{Eq.~(\ref{#1})}

\newcommand{\si}{\hyperref[si]{Supplementary Information}}

\newcommand{\titleSuppInfo}{
    \begin{center}{
        \titlesize \titlefont 
        \phantomsection \label{si}
        Supplementary Information for: \\ \vspace{5mm}
        \titleMainText \\ \vspace{5mm}
        }
    \end{center}
}
\newcommand{\beginSuppInfo}{
    \clearpage
    \setcounter{page}{1}
    \setcounter{equation}{0}
    \setcounter{figure}{0}
    \renewcommand{\thepage}{S\arabic{page}}    
    \renewcommand{\theequation}{S\arabic{equation}}
    \renewcommand{\thefigure}{S\arabic{figure}}
    \onecolumn
    \titleSuppInfo
}

\newcommand{\titleMainText}{
    Fourth-order quantum master equation for ab initio relaxation of metastable molecular spins
}

\title{\titleMainText}

\author{Andrea Mattioni}
    \affiliation{School of Mathematical and Physical Sciences, University of Sheffield, Sheffield S3 7RH, United Kingdom}
    \alsoaffiliation{Department of Chemistry, University of Manchester, Manchester M13 9PL, United Kingdom}
    \email{a.mattioni@sheffield.ac.uk}
\author{Jake Iles-Smith}
    \affiliation{School of Mathematical and Physical Sciences, University of Sheffield, Sheffield S3 7RH, United Kingdom}
\author{Ahsan Nazir}
    \affiliation{Department of Physics and Astronomy, University of Manchester, Manchester M13 9PL, United Kingdom}
\author{Nicholas F. Chilton}
    \affiliation{Research School of Chemistry, The Australian National University, Canberra, ACT 2601, Australia}
    \alsoaffiliation{Department of Chemistry, University of Manchester, Manchester M13 9PL, United Kingdom}
    \email{nicholas.chilton@anu.edu.au}

\changefontsize{10pt}

\begin{document}

\maketitle

\begin{abstract}
    {\bf
    Predicting the relaxation and decoherence dynamics of molecular spins is crucial for their application in quantum technologies. 
    While standard rate models effectively capture population decay, tracking quantum coherence during multi-phonon processes requires higher-order open quantum system formulations. 
    Here, we present a time-convolutionless fourth-order (TCL4) quantum master equation implemented via a Pad\'e expansion of the bath correlation functions.
    This approach reduces traditionally intractable multi-dimensional integrals to efficient tensor contractions, enabling the first \textit{ab initio} TCL4 simulation of a realistic multi-level molecular spin coupled to thousands of vibrational modes. 
    Our model recovers the competition between one- and two-phonon spin dynamics without \textit{ad hoc} regularisations, and predicts ground-state dephasing rates that are substantially slower and exhibit a different temperature dependence than previous estimates based on extensions of Fermi's golden rule. 
    Furthermore, we demonstrate that population-coherence mixing occurs exclusively on ultrafast timescales, rigorously justifying the use of population-only models for the metastable dynamics of single-molecule magnets.
    }
\end{abstract}

\section{Introduction}

The theory of open quantum systems (OQS) establishes a rigorous foundation for describing the dissipative dynamics of quantum systems interacting with their environment \cite{breuerpetruccionebook, rivashuelga}. 
It provides the framework to interrogate the role of electron-phonon interactions and other sources of decoherence in solid-state systems \cite{ maykuhn, weiss}, a challenge that remains central to the design of reliable quantum technologies. 
At the core of OQS theory is the partitioning of physical degrees of freedom into \textit{system} and \textit{bath}, representing the relevant part that can be directly probed and used to store and process quantum information, and the macroscopic thermal environment that interacts with it, respectively.
This separation often becomes blurry in molecular systems, where sharp long-lived vibrational modes can drive significant mixing between electronic and vibrational states \cite{VibronicQTM, CaycedoSoler2022}.
Through spin-orbit coupling, these vibrations dictate the behaviour of quantum coherence within spin multiplets, on which most implementations of molecular quantum technologies rely \cite{Troiani2011review, GaitaArino2019review}.

Molecular spin systems can also exhibit long-lived magnetic memory, functioning as single-molecule magnets (SMMs), which offer the prospect of nanoscale information storage over timescales of seconds at liquid nitrogen temperatures\cite{Goodwin2017, EmersonKing2025nature}.
The energy landscape of these systems is typically characterised by degenerate sub-levels and metastable ground states, brought about by strong magnetic anisotropy \cite{chilton2022annurev, chiton2025practical}. 
The presence of exact or near-degeneracies facilitates long-lived quantum coherence, operating on timescales that can coexist with the slow, metastable transfer of populations between these states.

Efficient and accurate modelling of long-time dissipative dynamics enables the prediction of relaxation timescales directly from \textit{ab initio} calculations \cite{Nabi2023}, offering a powerful tool for \textit{in silico} chemical design of molecular qubits and SMM candidates. 
Standard rate models, based on time-dependent perturbation theory in the system-bath interaction, yield good agreement with magnetisation decay measurements across temperatures ranging from a few to hundreds of kelvin \cite{SpinPhononReview}. 
However, these population-centric methods cannot access the evolution of quantum coherences and their back-action on population dynamics. 
Density matrix formalisms based on a weak system-bath coupling approximation, such as the Lindblad and Redfield quantum master equations (QMEs), resolve this limitation and have been recently employed to map the role of non-secular couplings in SMMs \cite{lunghi2022oqs}. 
Yet, the Redfield QME is restricted to second-order system-bath interactions. 
Capturing critical relaxation and transport phenomena, such as charge co-tunneling in quantum dots or the low-temperature two-phonon Raman relaxation mechanism in SMMs, requires higher-order terms \cite{Timm2008, grifoni2010, SpinPhononReview}.
Incorporating these higher-order effects requires a systematic perturbative expansion of the dynamics. 
The $T$-matrix formalism offers a natural extension of Fermi's golden rule (FGR), yielding relatively simple rate expressions in terms of system-bath coupling operators \cite{Timm2008}. 
While initially restricted to population dynamics, the method was later generalised to coherences via superoperator formulations \cite{Timm2011}. 
Recently, Lunghi extended this approach to the full spin density matrix up to fourth order, writing the two-phonon generator in Lindblad form with jump operators built from second-order transition amplitudes, and used it to calculate \textit{ab initio} relaxation and dephasing rates in a dysprosium SMM \cite{lunghi2026}.
This work identified a two-phonon pure-dephasing mechanism that limits the coherence of the ground Kramers doublet to nanosecond timescales, many orders of magnitude faster than magnetisation reversal \cite{lunghi2026}.
A known difficulty of $T$-matrix approaches is that squared second-order amplitudes contain secular divergences when an intermediate state becomes resonant. These correspond to sequential one-phonon processes that are already described at second order, and they must be removed by a regularisation procedure \cite{Timm2008, grifoni2010, Timm2011}.
These divergences are naturally bypassed in frameworks derived from the Nakajima-Zwanzig (NZ) equation, which recasts the exact OQS dynamics into a QME featuring a time-nonlocal memory kernel.
Alternatively, a time-local rate equation can be constructed by expressing the NZ kernel as a time-convolutionless (TCL) generator, then expanded to order $n$ in the system-bath coupling (TCL$n$) \cite{breuerpetruccionebook,PhysRevE.73.016139,grifoni2010, Timm2011}. 
The primary bottleneck of the TCL$n$ expansion is its rapidly increasing complexity with $n$, leading to combinatorial growth of terms, each of which requires evaluation of $(n-1)$-dimensional nested integrals. 
This historically rendered TCL4 impractical for multi-level systems coupled to realistic vibrational environments, limiting its application to two-level systems coupled to unstructured thermal baths \cite{Jang2002, PhysRevA.81.042103,  10.1063/5.0255350}.
Recent theoretical efforts have sought to simplify TCL expansions via diagrammatic formulations \cite{grifoni2010, bing2024}, recursive relations \cite{Ferialdi2018, Gasbarri2025}, or by reducing the nested integrals in TCL4 to one-dimensional forms for efficient computation and identification of infrared divergences \cite{crowder2024invalidation}.
However, these methods remain mostly limited to toy-model Hamiltonians and non-degenerate systems, which allow to clearly separate the slow population relaxation timescale from the faster coherent oscillations.

These well-known challenges in extending dissipative OQS dynamics beyond second-order approximations for realistic molecular systems, make comparison between different methods especially important for validating theoretical predictions.
This is especially true for phenomena that are particularly elusive to measure, such as decoherence between metastable states in SMMs:
this is notoriously difficult to probe experimentally due to the vanishing magnetic dipole between degenerate ground states in the absence of external magnetic fields,
resulting in EPR-silent transitions.

Here, we introduce an efficient implementation of a TCL4 QME and utilise it to predict \textit{ab initio} relaxation and dephasing rates across a wide temperature range in a slow-relaxing dysprosium-based SMM, based on a fully-\textit{ab initio} model of the spin-phonon coupling. 
To overcome the traditional integration bottleneck, our approach leverages a Pad\'{e} expansion of the bath correlation function (BCF), analogous to techniques regularly employed in hierarchical equations of motion (HEOM)
\cite{Tanimura1989,  Tanimura2020, Hu2010, Takahashi2024}. 
This generalises similar results recently obtained for excitonic energy transfer \cite{Trushechkin2019}.
Our formulation allows evaluation of the high-dimensional integrals defining the TCL4 rates directly as tensor contractions. 
Consequently, we achieve a massive acceleration in generating QME rates, enabling the simultaneous inclusion of thousands of vibrational modes interacting with a sixteen-dimensional $J=15/2$ electron spin multiplet. 
Furthermore, we explicitly account for exact degeneracies between spin sublevels by solving the resulting dynamics within the slowly-evolving secular subspace.
For the ground Kramers doublet, we show that our TCL4 implementation describes the same two-phonon relaxation and pure-dephasing processes as the regularised $T$-matrix approach\cite{lunghi2026}, confirming that phonon-induced dephasing is orders of magnitude faster than magnetisation reversal.
We also show that population-coherence mixing predominantly affects time evolution on ultrafast timescales (10$^{12}$--10$^{14}$~s) and therefore does not influence metastable dynamics, explaining the success of FGR approaches for the prediction of relaxation rates in SMMs.

\begin{figure}[t!]
    \centering
    \includegraphics[width=\halfwidth]{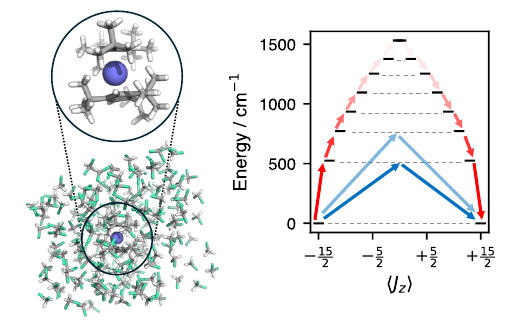}
    \caption{Solvated dysprosocenium in dichloromethane and energy levels of the ground angular momentum multiplet with $J=15/2$. Red and blue arrows represent one-phonon (Orbach) and two-phonon (Raman) spin relaxation mechanisms. The angular momentum quantisation axis is $z$, passing through the centres of the two cyclopentadienyl ligands.
    }
    \label{f:energylevels}
\end{figure}

\begin{figure}[t!]
    \centering
    \includegraphics[width=\halfwidth]{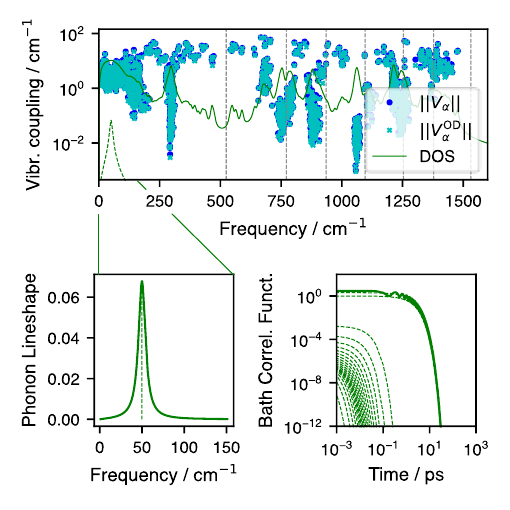}
    \caption{
    Top: Vibronic coupling of normal modes below 1600~cm$^{-1}$, expressed as the matrix norm of the spin-phonon coupling operators $\lVert V_\alpha \rVert$ (blue dots).
    Cyan crosses represent vibronic coupling arising only from off-diagonal elements of $V_\alpha$. 
    Phonon density of states is shown in green, with the contribution of one mode at 50~cm$^{-1}$ highlighted for comparison.
    Vertical dashed lines indicate electronic energy levels at equilibrium.
    Bottom: Brownian lineshape of a vibration at 50~cm$^{-1}$ and bath correlation function at $T=100$~K. Dashed lines represent single exponential contributions from Pad\'e poles.
    }
    \label{f:vibrations}
\end{figure}

\section{Theory}
\subsection{\textit{Ab initio} linear vibronic coupling}

We focus on a dysprosocenium SMM, consisting of a dysprosium ion Dy(III) enclosed between two tri-\textit{tert}-butyl-substituted cyclopentadienyl rings.\cite{Goodwin2017}
In order to reproduce a realistic phonon environment, we place the SMM in a frozen dichloromethane solution (\fref{f:energylevels}).
This gives rise to a large number of low-frequency pseudo-acoustic modes (\fref{f:vibrations} top), delocalised over both the SMM and solvent molecules.
The relaxation dynamics of this complex was experimentally characterised over a range of temperatures spanning one- and two-phonon relaxation processes \cite{Goodwin2017}, 
and its dephasing time was recently calculated by Lunghi using a $T$-matrix approach \cite{lunghi2026}.

The equilibrium geometry and normal modes of the solvated SMM were obtained at the density-functional level of theory, whereas the equilibrium electronic structure was determined via complete active space self-consistent field spin–orbit (CASSCF-SO) calculations, and subsequently projected onto an effective crystal-field Hamiltonian for the ground angular momentum multiplet with $J=15/2$.
Spin–phonon couplings were obtained at the same level of theory as analytic derivatives of the molecular Hamiltonian with respect to normal coordinates \cite{Staab2022}.
The present \textit{ab initio} models are exactly the same as those used in our previous work on quantum tunnelling of the magnetisation \cite{VibronicQTM}, where an in-depth description of the computational methods can be found.

This procedure yields an \textit{ab initio} linear vibronic coupling Hamiltonian
\begin{equation} \label{e:LVC_Hamiltonian}
    H=H_\mathrm{S} + H_\mathrm{B} + \sum_{\alpha=1}^M V_\alpha Q_\alpha
\end{equation}
where $Q_\alpha = b_\alpha + b_\alpha^\dagger$ is the dimensionless coordinate of the normal mode at frequency $\omega_\alpha$, and 
$V_\alpha$
is the corresponding system coupling operator.
The number of vibrational modes $M$ can easily exceed $10^3$ when taking into account pseudo-acoustic phonons.
In the absence of magnetic fields, the equilibrium system Hamiltonian $H_\mathrm{S}$ consists of $D=(2J+1)/2=8$ exactly degenerate doublets, formed by states $\ket{m_\pm}$ with positive/negative $\langle J_z \rangle$ at energy $E_m$, with $m=0,\dots,D-1$.
The bath Hamiltonian is usually considered to be $H_\mathrm{B} = \sum_\alpha \omega_\alpha b_\alpha^\dagger b_\alpha$, 
but it can in principle be extended to include anharmonic interactions and couplings to residual phonon baths causing broadening of the normal modes, as we discuss below.

Vibrations cause both energy shifts of the electronic states and transitions between them, respectively, through the diagonal and off-diagonal matrix elements of $V_\alpha$. The latter represent the main contribution to the electron-phonon coupling strength (\fref{f:vibrations} top).
Based on this observation, we neglect the diagonal elements, setting $\bra{m}V_\alpha\ket{m}=0$.
This drastically improves convergence of the relaxation rates (\si{}).

\subsection{Phonon lineshape and correlation function}

The effect of the vibrational bath on the reduced dynamics of the electronic degrees of freedom can be condensed into the BCF 
\begin{align} \label{e:bcf}
    c_\alpha (t) &= \langle e^{\ii H_\mathrm{B}t} Q_\alpha e^{-\ii H_\mathrm{B}t} Q_\alpha \rangle_\mathrm{B} \\
    &= \int_{-\infty}^\infty \dd{\omega}\  f_\alpha (\omega) \left( n(\omega) +1 \right)  e^{-\ii \omega t}, \nonumber
\end{align}
where $\langle\cdot\rangle_\mathrm{B}$ indicates the average over the thermal equilibrium state of the bath, $n(\omega)$ is the Bose-Einstein occupation number and  $f_\alpha(\omega)$ is the lineshape function of vibrational mode $\alpha$.
This is assumed to be an odd function of $\omega$ to account for both phonon absorption and emission, normalised on the positive frequency axis. 
If $H_\mathrm{B}$ only includes harmonic normal modes, the lineshape function reduces to 
$\delta(\omega-\omega_\alpha)-\delta(\omega+\omega_\alpha)$, and phonon broadening needs to be introduced \textit{a posteriori} via imaginary frequency shifts in the energy denominators appearing in the rate expressions coming from free propagators \cite{lunghi2022oqs, lunghi2026}.
However, if we include linear coupling terms between normal modes and a residual Ohmic phonon bath with friction coefficient $\gamma_\alpha$, the lineshape function takes the form of an anti-symmetrised Lorentzian centered around $\pm\omega_\alpha$ with half width at half maximum (HWHM) $\gamma_\alpha$ (\fref{f:vibrations} bottom). 
This is exactly equivalent to the spectral density of a Brownian underdamped oscillator \cite{CaldeiraLeggett, Garg1985, IlesSmith2014}.
In principle, the friction coefficient $\gamma_\alpha$ can depend on temperature and energy.
However, the long-time relaxation dynamics of SMMs is not particularly sensitive to its specific value \cite{Nabi2023, Nabi2024}, allowing us to treat it as a single phenomenological model parameter, which we set to 5~cm$^{-1}$, corresponding to typical phonon relaxation on a picosecond timescale.
In our calculations, this is the case for the Orbach regime, whereas the Raman rate and the ground-doublet dephasing rate scale approximately linearly with $\gamma$ (\si{}).
Despite approximating $\gamma_\alpha$ with a single value, we note that this way of accounting for phonon broadening is rooted in a microscopic model of friction rather than introduced \textit{ad hoc} to fix divergent expressions.

In order to simplify the calculation of the TCL QME, we expand the BCF as a sum of complex exponentials originating from the poles of the integrand in \eref{e:bcf},
\begin{equation}
\label{e:bcf_exp}
    c_\alpha (t) = \sum_{p=1}^P \ampli{\alpha}{p}  e^{-\decay{\alpha}{p}t}
    \mathrm{\quad with \quad } \mathrm{Re}\decay{\alpha}{p} > 0
\end{equation}
for $t>0$.
At finite temperature, this expansion becomes exact only in the limit $P\to\infty$, due to the infinite number of Matsubara poles of the Bose-Einstein factor $n(\omega)$ \cite{breuerpetruccionebook}.
Replacing the integrand in \eref{e:bcf} with its Pad\'e approximant leads to much faster convergence with $P$ \cite{Hu2010}.
For our purposes, we obtain converged results with $P=24$ Pad\'e poles for $T\geq15$~K, and results that are accurate to a few percent down to $T=10$~K (\si{}).

Two of these poles originate from the positive and negative frequency peaks of the Brownian lineshape corresponding to phonon emission and absorption, with complex decay rates $\gamma_\alpha \pm \ii \omega_\alpha$. 
These terms dominate the BCF at high temperatures (\fref{f:vibrations} bottom right). 
The remaining $P-2$ poles account for thermal corrections coming from $n(\omega)$, with purely real decay rates $B_{\alpha p}>0$, which are the same for all normal modes (see \si{}).

\subsection{One- and two-phonon generators}

The TCL expansion of the QME for the system's reduced density matrix $\rho$ takes the form
\begin{equation} \label{e:EOM}
    \frac{\dd{\rho}} {\dd{t}} = 
    \mathcal{L}^{(0)} \rho + 
    \mathcal{L}^{(2)} \rho + 
    \mathcal{L}^{(4)} \rho + \dots
\end{equation}
where $\mathcal{L}^{(0)}+\mathcal{L}^{(2)}+\mathcal{L}^{(4)}+\dots=\mathcal{L}$ constitutes the Liouvillian generator of the OQS dynamics.
The generator $\mathcal{L}^{(n)}$ comprises all $n$-th order contributions in the system-bath coupling $V_\alpha$ (odd orders vanish since $\langle Q_\alpha \rangle_\mathrm{B}=0$).
Transforming \eref{e:EOM} into the interaction picture with respect to 
the unitary closed-system dynamics generated by
$\mathcal{L}^{(0)}\rho = -\ii [H_\mathrm{S},\rho]$, 
the TCL2 generator takes the form (where h.c. denotes the hermitian conjugate)
\begin{multline} \label{e:L2}
    \mathcal{L}^{(2)} \rho = - \sum_\alpha \int^{t}_{0} \dd{t_1}\ c_{\alpha}(t-t_1) [V_\alpha (t), V_\alpha (t_1) \rho ] \\ + \mathrm{h.c.}
\end{multline}
corresponding to the standard Redfield equation.
The fourth-order generator takes a considerably more complex form \cite{breuerpetruccionebook}
\begin{multline} \label{e:L4}
    \mathcal{L}^{(4)}{\rho} = \sum_{\alpha\beta} \int_0^t \text{d}t_1 \int_0^{t_1} \text{d}t_2 \int_0^{t_2}  \text{d}t_3 \Big\{ \\
  +
 c_\alpha(t-t_2) c_\beta(t_1-t_3)\ [V_\alpha(t),[V_\beta(t_1),V_\alpha(t_2)]V_\beta(t_3) \rho ]  \\
  -
 c_\alpha^*(t-t_2) c_\beta(t_1-t_3)\ [V_\alpha(t),V_\beta(t_3) \rho [V_\beta(t_1),V_\alpha(t_2)]]  \\
  +
 c_\alpha(t-t_3) c_\beta(t_1-t_2)\ [V_\alpha(t),[V_\beta(t_1),V_\alpha(t_3)]V_\beta(t_2) \rho]  \\
  -
 c_\alpha^*(t-t_3) c_\beta(t_1-t_2)\ [V_\alpha(t),V_\beta(t_2) \rho [V_\beta(t_1),V_\alpha(t_3)]]  \\
  +
 c_\alpha(t-t_3) c_\beta(t_1-t_2)\ [V_\alpha(t),[V_\beta(t_1),[V_\beta(t_2),V_\alpha(t_3)]\rho]]
 \\ \Big\}  + \text{ h.c.}
\end{multline}
Decomposing the operators $V_\alpha$ onto the system energy eigenstates and collecting all time-dependent factors, we can isolate the time integrals and rewrite $\mathcal{L}^{(2)}$ and $\mathcal{L}^{(4)}$ in terms of spectral functions of the form
\begin{equation}
\label{e:Gamma}
\Gamma_\alpha(\omega_1) = \int_0^t \dd{t_1} e^{\ii \omega_1 (t-t_1)} c_\alpha(t-t_1)
\end{equation}
\begin{multline}
\label{e:R1}
R_{\alpha\beta}(\omega_1,\omega_2,\omega_3) =
\int_0^t\dd{t_1}\int_0^{t_1}\dd{t_2}\int_0^{t_2}\dd{t_3} \\
e^{\ii \omega_1 (t-t_1) + \ii \omega_2 (t-t_2) + \ii \omega_3 (t-t_3)}
c_\alpha(t-t_2)c_\beta(t_1-t_3)
\end{multline}
where $\omega_{1,2,3}$ indicate differences between energy levels of $H_\mathrm{S}$, e.g. $\omega_1 = \omega_{ij} = E_i - E_j$.
The complete set of fourth-order spectral functions is given in the \si{}.

It is instructive to compare \eref{e:L4} with the fourth-order $T$-matrix generator recently employed by Lunghi \cite{lunghi2026}.
There, $\mathcal{L}^{(4)}$ is written in Lindblad form with jump operators given by second-order transition amplitudes, i.e. products $V_\alpha V_\beta$ connected by free propagators.
This only captures terms in which system operators act on $\rho$ in pairs, $V_\alpha V_\beta \rho V_\alpha V_\beta$ and $V_\alpha V_\beta \rho V_\beta V_\alpha$, together with the corresponding trace-preserving terms, in which pairs of operators act on $\rho$ from the left or from the right, such as $V_\alpha V_\beta V_\beta V_\alpha \rho$ and $V_\alpha V_\beta V_\alpha V_\beta \rho$.
The nested commutators in \eref{e:L4} contain further terms that cannot be written in this form.
These include terms in which three system operators act on one side of $\rho$ (e.g. $V_\alpha V_\beta V_\alpha \rho V_\beta$), which describe interference between a direct one-phonon transition and a third-order amplitude, and their trace-preserving partners, which include terms such as $V_\alpha V_\alpha V_\beta V_\beta \rho$, where the operators belonging to the same mode are adjacent. 
Moreover, \eref{e:L4} is obtained from a cumulant expansion, in which reducible products of second-order contributions are subtracted. This removes the sequential one-phonon contributions that give rise to the resonant divergences of the $T$-matrix approach, so that no regularisation is required.
We note that the two generators may also differ in the coefficients multiplying terms with the same operator structure, since in \eref{e:L4} these are given by the time-integrated spectral functions, whereas the $T$-matrix approach relies on energy-conserving transition amplitudes with regularised resonances. 
A term-by-term comparison of the two generators, and therefore the attribution of any difference between the corresponding rates to specific contributions, is not straightforward and is beyond the scope of this work.

\subsection{Long-time limit and secular generator}

The TCL expansion accounts for bath memory effects and back-action due to the explicit time-dependence in \eref{e:Gamma} and \eref{e:R1} and multi-time correlations in \eref{e:R1}.
Since we are primarily interested in the slow relaxation occurring on long timescales, we consider the limit $t\to\infty$.
The dynamics become memoryless, i.e. Markovian, described by 
a QME with time-independent rates.
In the long-time limit, we can isolate the action of the Liouvillian $\mathcal{L}$
on the secular subspace formed by matrix elements of $\rho_{ij}$ between degenerate or quasi-degenerate states that satisfy $\omega_{ij}\approx 0$.
This includes populations and coherences within degenerate doublets, neglecting the much faster evolution of non-secular inter-doublet coherences.
This procedure is known as secular approximation (SA).
%

Terms of the type $(VVV)_{ni}\rho_{ij}V_{jm}$ survive the SA  if $V_{jm}\neq0$ for states $j,m$ in the secular subspace.
Within the ground doublet of a Kramers ion in zero field, $\bra{0_+}V_\alpha\ket{0_-}=0$ by time-reversal symmetry, and such terms vanish, whereas they do not vanish for non-Kramers ions, strong magnetic fields, and tunnel-split or clock-transition states.

Lastly, we note that a fully consistent evaluation of the fourth-order generator restricted to the secular subspace requires accurate consideration of Van Vleck terms, accounting for second-order coupling between secular and non-secular subspaces.
These terms were not considered in previous work on the magnetisation dynamics of SMMs \cite{lunghi2026, lunghi2022oqs}.
In our case, we find that this correction leads to unphysical dynamics, which we ascribe to inconsistent numerical cancellations between Van Vleck and TCL4 terms (\si{}).

\subsection{Numerical evaluation of TCL4 terms}

Numerical evaluation of the multi-frequency spectral functions of order $n\geq 4$ can become extremely expensive. When considering all possible pairs of vibrational modes and combinations of system transitions, the number of terms represented by \eref{e:R1} scales as $M^2 D^6$, which in our case is of the order of $10^{12}$ for $M\approx 10^3$, each one involving a triple integral.
The pole expansion of the BCF in \eref{e:bcf_exp} dramatically reduces this cost, allowing us to analytically evaluate these spectral functions as algebraic expressions.
In the long-time limit $t\to\infty$, these can be expressed as contractions of one- and two-phonon tensors
\begin{align}
   \label{e:tensor_Gamma}
   \Gamma_{\alpha p}^{ij}  & = \frac{1}{\decay{\alpha}{p}-\ii\omega_{ij}} \\
   \label{e:tensor_Delta}
   \Delta_{\alpha p, \beta q}^{ij}  & = \frac{1}{\decay{\alpha}{p}+\decay{\beta}{q}-\ii\omega_{ij}}
\end{align}
leading to the simple expression of \eref{e:Gamma} as
$\Gamma_\alpha(\omega_{ij})=\sum_p A_{\alpha p} \Gamma^{ij}_{\alpha p}$.
The two-phonon case is less straightforward:
due to the structure of \eref{e:L4}, the frequencies $\omega_{1,2,3}$ found in \eref{e:R1} only appear in specific combinations, for example leading to 
$R_{\alpha\beta}(\omega_{ba}, \omega_{cb}, \omega_{ic}) = \sum_{pq} A_{\alpha p} A_{\beta q} \Gamma_{\alpha p}^{ia} \Gamma_{\beta q}^{ic} \Delta_{\alpha p, \beta q}^{ib}$ (see \si{} for more details).
The cost of storing the tensor in \eref{e:tensor_Delta} drops to $M^2 P^2 D^2$, much lower than the one required for the general form in \eref{e:R1}.
Moreover, considering that the decay rate $B_{\alpha p}$ only depends on $\alpha$ for the two poles $p$ originating from the lineshape function, this is further reduced to $4 M^2 D^2 + \mathcal{O}(M)$.

Calculating the matrix elements of the generator $\mathcal{L}_{nm,ij} = \bra{m} (\mathcal{L}\ket{i}\bra{j}) \ket{n}$ then turns into a problem of finding efficient contractions of the tensors in \eref{e:tensor_Gamma} and \eref{e:tensor_Delta} with matrix elements of the system coupling operators $V_\alpha$.
This can be done efficiently with optimised tensor contraction software packages such as \texttt{opt\_einsum} \cite{opteinsum}, leading to savings of up to $10^8$ flops for some of the terms appearing in $\mathcal{L}^{(4)}$ compared to naive contraction approaches (\si{}).

In the following, evaluation of $\mathcal{L}^{(4)}$ is restricted to the ground doublet, with
excited doublets are still included as virtual intermediate states, in line with other approaches to two-phonon relaxation in SMMS \cite{lunghi2026}.
This makes evaluation of the generators much more computationally affordable.
We note that our approach allows for a straightforward evaluation of the contributions to two-phonon relaxation arising from higher-lying doublets.
However, we find that this results in unphysical relaxation dynamics, characterised by negative rates for a wide range of temperatures and an unphysically fast relaxation dynamics, as we discuss in the \si{}.
Identifying the origin of this behaviour 
would require a term-by-term analysis that is beyond the scope of this work, but is required for a general theory of spin-phonon relaxation.

\section{Results}

Relaxation and dephasing rates are obtained by diagonalisation of the TCL4 generator $\mathcal{L}=\mathcal{L}^{(0)}+\mathcal{L}^{(2)}+\mathcal{L}^{(4)}$
within the secular subspace.
This yields
$\mathcal{L} R_k = \lambda_k R_k$, with complex relaxation rates $\lambda_k$ satisfying $\mathrm{Re}\lambda_k \leq 0$ and their corresponding right eigenvectors $R_k$.
These represent the relaxation eigenmodes of the system
\begin{equation} \label{e:relax}
    \rho(t) = R_0 + \sum_{k>0} c_k e^{\lambda_k t} R_k 
\end{equation}
with coefficients $c_k$ determined by the overlap between the initial state $\rho(0)$ and the left eigenvectors.
$R_0$ denotes the steady state ($\lambda_0 = 0$), which we confirm to coincide with the system's thermal equilibrium state within the numerical accuracy of our model.
This is true despite the presence of population-coherence mixing and composite system-bath interactions, which can in principle introduce steady-state coherence and corrections to thermal populations \cite{breuerpetruccionebook, guarnieri2018, PhysRevE.83.031117, IlesSmith2014}.

The doubly-degenerate energy level structure of the system leads to a characteristic spectrum of the Liouvillian for metastable OQS \cite{garrahan2016, garrahan2021}, exhibiting a few slow relaxation eigenmodes, well separated from the bulk of fast-relaxing eigenmodes.
\fref{f:liouv_spectrum} (left) shows the Liouvillian spectrum at $T=100$~K, formed by a group of modes relaxing on a picosecond timescale, and three slow relaxation modes.
The slowest of these ($\lambda_1$)
corresponds to the population transfer between ground states, while the next slowest ones ($\lambda_2=\lambda_3^*$) describe decoherence of the ground doublet.
Neither of the slow-relaxing eigenmodes show significant population-coherence mixing; this would become relevant only for much faster dynamics taking place on picosecond timescales (see \si).

\begin{figure}[t!]
    \centering
    \includegraphics[width=\halfwidth]{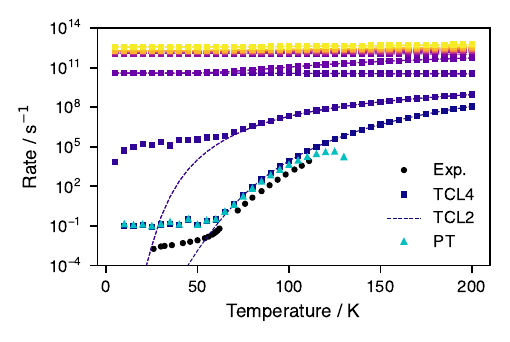}
    \caption{Relaxation rates as a function of temperature. Squares (dashed lines) correspond to the negative real part of eigenvalues of the secular TCL4 (TCL2) generator, ordered from slowest to fastest (purple to yellow). Cyan triangles represent the slowest relaxation rate calculated with perturbation theory (PT) in the cross-barrier coupling. Black circles indicate experimentally measured rates \cite{Goodwin2017}.
    Above $\approx60$~K, relaxation occurs by one-phonon (Orbach) processes, captured already by TCL2; below $\approx60$~K it occurs by two-phonon (Raman) processes, captured by TCL4 and in agreement with PT.}
    \label{f:sweep_rates}
\end{figure}

\begin{figure}[h!]
    \centering
    \includegraphics[width=\halfwidth]{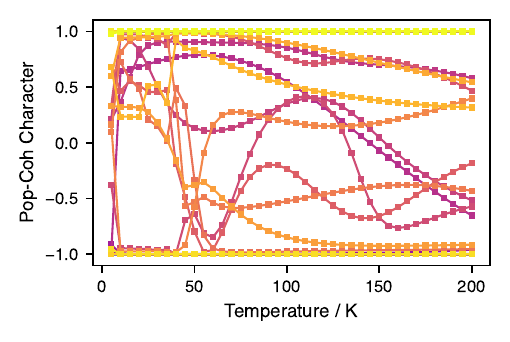}
    \caption{Population-coherence mixing as a function of temperature. Population-coherence character corresponds to $\chi$ from \eref{e:pop-coh}, taking the values $\pm 1$ for pure population/coherence character, and 0 for perfect mixing. Eigenvectors are labelled by the same colors as \fref{f:sweep_rates}, from slowest to fastest (purple to yellow).}
    \label{f:sweep_popcoh_eig}
\end{figure}


The slowest TCL4 rate in \fref{f:sweep_rates} reproduces the two characteristic regimes of magnetic relaxation in SMMs \cite{Goodwin2017}, which are visible in the experimental data (black circles).
Above about 60~K the measured rate increases steeply with temperature. In this \emph{Orbach} regime, relaxation proceeds by the real absorption of a single phonon resonant with the energy gap to an excited doublet, followed by emission, so that it is thermally activated and already described by the one-phonon generator $\mathcal{L}^{(2)}$. Here TCL2 (dashed line) and TCL4 (squares) agree with each other.
Below about 60~K the measured rate flattens and depends only weakly on temperature. There are too few phonons resonant with the gap for the Orbach mechanism to operate, and relaxation proceeds instead by two-phonon \emph{Raman} processes: one phonon is absorbed and another emitted, with the excited doublets acting only as virtual intermediate states. These processes appear at fourth order in the spin-phonon coupling, through $\mathcal{L}^{(4)}$.
In this regime the two generators part ways: the TCL2 rate drops by many orders of magnitude as temperature decreases and falls out of the plotted range, since it contains only one-phonon processes, whereas the TCL4 rate follows the experimental trend and levels off.

We note that the \textit{ab initio} rate consistently overestimates magnetic relaxation, especially in the Raman regime.
This inconsistency cannot be attributed to the TCL QME method, since it is present in previously reported results obtained via FGR and $T$-matrix approaches \cite{Goodwin2017, lunghi2026, Nabi2023}, and other examples show underestimation of the rates \cite{EmersonKing2026axial},
suggesting that these discrepancies likely originate from the underlying density-functional theory approximations for obtaining the phonon modes and/or the inherent approximations in the multiconfigurational \textit{ab initio} calculations such as omission of dynamic electron correlation.

The magnetisation decay rate at low temperature can be recovered exactly avoiding diagonalisation of the generator $\mathcal{L}$ by means of perturbation theory (PT).
In the \si{}, we discuss how the generator $\mathcal{L}$ can be partitioned into a TCL2 component that thermalises populations on either side of the energy barrier (positive or negative $\langle J_z \rangle$ in \fref{f:energylevels}), and a perturbative component comprised by TCL4 contributions and TCL2 cross-barrier transitions.
Treatment of the problem with PT allows one to obtain relaxation rates that are consistent with the perturbative expansion of the generator in \eref{e:EOM}, explicitly highlighting the role of relaxation through virtual excited doublets.
These become increasingly dominant at high temperature, leading to a breakdown of PT.

The second slowest rate in \fref{f:sweep_rates} represents dephasing of the ground doublet.
This shows a similar qualitative temperature-dependence to the magnetisation decay rate, with a characteristic switch in temperature dependence, coinciding with the temperature below which two-phonon mechanisms dominate the magnetisation decay rate below 60~K. 
This contrasts with recent results of Lunghi, where the temperature-dependence of the dephasing rate does not show a clear change \cite{lunghi2026}.
Moreover, we find that the TCL4 dephasing rate is consistently slower than the one calculated by Lunghi, which is approximately $10^9$ times faster than population relaxation, while our TCL4 QME yields a dephasing rate below 1~MHz in the Raman regime.

\fref{f:sweep_rates} also shows that, with the exception of demagnetisation and dephasing of the ground doublet, all other faster processes are very well described by a one-phonon mechanism (TCL2) down to 5~K.

\section{Discussion}

One of the principal strengths of our theoretical description is its foundation on the NZ equation, which provides an exact framework for the reduced density matrix dynamics and removes the resonant contributions that $T$-matrix formulations must regularise. 
Because this approach treats populations and coherences on an equal footing, it offers a rigorous test for the approximations commonly employed to describe the long-time dissipative dynamics of SMMs. 
Specifically, we can directly evaluate the validity of decoupling the evolution of populations and coherences. To do so, we introduce the following quantity, defined on the relaxation eigenmodes $R_k$,
\begin{equation} \label{e:pop-coh}
    \chi (R) = \lVert \mathcal{P}R \rVert - \lVert \mathcal{C}R \rVert
\end{equation}
where $\lVert \cdot \rVert $ denotes the Frobenius matrix norm, and $\mathcal{P}$ and $\mathcal{C}$ denote projection super-operators on populations and coherences that return the diagonal and off-diagonal parts of $R$ in the system energy eigenbasis.
This quantity takes values in the range $-1 \leq \chi \leq 1 $, where $\chi=-1$ indicates pure coherence and $\chi=1$ indicates pure population decay, and $\chi=0$ represents complete mixing between the two. Therefore, $\chi(R)$ represents the population-coherence character of a relaxation eigenmode $R$.

Evaluating the temperature dependence of $\chi$ for the secular relaxation eigenmodes introduced in \eref{e:relax}
reveals that population-coherence mixing plays a significant role only for fast-relaxing modes in the picosecond range (\fref{f:sweep_popcoh_eig}).
The two slowest modes associated with ground-doublet relaxation and dephasing maintain a pure character $\chi=\pm1$ across the whole temperature range from 5~K to 200~K.
This result rigorously justifies the historical reliance on population-centric approaches such as FGR for predicting metastable dynamics of SMMs. 
Although mixed relaxation pathways persist beyond 200~K, they do not meaningfully influence the slow magnetisation decay and dephasing timescales.

Both our TCL4 derivation herein and the regularised $T$-matrix approach of Ref.~\citenum{lunghi2026} show that phonons impose a fundamental coherence limit on ground Kramers doublet of highly anisotropic SMMs.
However, the two approaches differ in their structure of the fourth-order generator, which highlights some areas in which the TCL4 approach might be more useful.
The first is that the TCL4 route shows no secular divergences by construction. 
Secondly, TCL4 gives rise to additional terms, like the ones describing interference between first and third-order amplitudes, which are absent in Lindblad formalisms. These will contribute when slow states are directly coupled (e.g. for non-Kramers ions, clock transitions and spins in strong magnetic fields): these are some cases that may arise for molecular qubits rather than SMMs.
However, on the other hand, the TCL4 generator, unlike Lindblad generators, is not guaranteed to preserve positivity, which must be verified \textit{a posteriori}. In our calculations all eigenvalues satisfy $\mathrm{Re}\lambda_k\le0$ at all temperatures considered. Cases in which this fails are discussed in the \si{}.

Finally, we note that the results above rely on a ground-doublet evaluation of $\mathcal{L}^{(4)}$, which avoids unphysical relaxation dynamics whose origin is still under investigation. 
The inclusion of excited doublets breaks the positivity of the generator, as does the inclusion of non-secular Van Vleck corrections at fourth order arising from combinations of second order processes.
Because the slow rates are more than ten orders of magnitude smaller than the rates entering $\mathcal{L}^{(2)}$, the slow eigenvalues are extremely sensitive to how fourth order contributions are calculated (\si{}).
Despite the success of the framework presented here, a general and numerically robust implementation of the TCL4 generator, valid for all doublets and consistent with the Van Vleck correction, requires further work.

\section{Conclusions}

We have presented an efficient formulation of two-phonon relaxation processes within a rigorous framework provided by open quantum systems theory. 
Employing a Pad\'e expansion of the bath correlation functions, we have realised the first implementation of a time-convolutionless fourth-order quantum master equation for a realistic multi-level molecular system coupled to thousands of vibrational modes, based on an \textit{ab initio} description of vibronic coupling. 
Our formulation reduces computationally intractable multi-dimensional memory integrals into efficient tensor contractions, facilitating rigorous higher-order simulations including thousands of vibrational modes.
The approach enables the simultaneous description of one- and two-phonon processes causing slow magnetisation decay, phonon-induced decoherence between degenerate sublevels, and population-coherence mixing. 
Through this comprehensive treatment, we have verified that metastable spin dynamics in a prototypical dysprosium SMM does not exhibit significant population-coherence mixing, whose influence is limited to ultrafast one-phonon relaxation processes, thereby rigorously validating the decoupling approximations used in standard rate models for magnetisation decay.
For the ground-doublet dephasing of Kramers SMMs, our results corroborate the phonon-limited coherence recently predicted with a regularised $T$-matrix approach \cite{lunghi2026}, while our TCL4 framework herein extends this description to resonant conditions and to systems with directly coupled slow states, such as non-Kramers ions and clock-transition qubits.

\section{Acknowledgements}

The authors thank the European Research Council for a Starting Grant (StG-851504), and the Computational Shared Facility at The University of Manchester for access to computational resources.

\bibliography{References}

\beginSuppInfo

\section{Quantum Master Equation for one- and two-phonon processes}

In the interaction picture with respect to the uncoupled Hamiltonian $H_\text{S} + H_\mathrm{B}$, 
the equation of motion for the reduced density matrix of the system can be written as (time-convolutionless expansion) \cite{breuerpetruccionebook}
\begin{equation} \label{eq.EOM}
    \frac{\dd{\rho}} {\dd{t}} = \mathcal{L}^{(2)} \rho + \mathcal{L}^{(4)}\rho + \dots
\end{equation}

The second-order generator is (Redfield theory)
\begin{equation} \label{eq.L2}
    \mathcal{L}^{(2)} \rho = - \sum_\alpha \int^{t}_{0} \dd{t_1}\ c_{\alpha}(t-t_1) [V_\alpha (t), V_\alpha (t_1) \rho ] + \mathrm{h.c.}
\end{equation}
where $ c_\alpha(t) = \mathrm{Tr}_\mathrm{B} \left[ Q_\alpha (t) Q_\alpha(0) \rho_\mathrm{B} \right]$
denotes the bath correlation function (BCF) and the time evolution of the operators $V_\alpha (t)$ and $Q_\alpha (t)$ is generated by the uncoupled Hamiltonian $H_\mathrm{S}+H_\mathrm{B}$.
The time-convolutionless form of the fourth-order generator is obtained as \cite{breuerpetruccionebook}
\begin{align} \label{eq.L4}
    \mathcal{L}^{(4)}{\rho} = \sum_{\alpha\beta} & \int_0^t \text{d}t_1 \int_0^{t_1} \text{d}t_2 \int_0^{t_2}  \text{d}t_3 \Big\{ \\
 & +
 c_\alpha(t-t_2) c_\beta(t_1-t_3)\ [V_\alpha(t),[V_\beta(t_1),V_\alpha(t_2)]V_\beta(t_3) \rho ] \nonumber \\
 & -
 c_\alpha^*(t-t_2) c_\beta(t_1-t_3)\ [V_\alpha(t),V_\beta(t_3) \rho [V_\beta(t_1),V_\alpha(t_2)]] \nonumber \\
 & +
 c_\alpha(t-t_3) c_\beta(t_1-t_2)\ [V_\alpha(t),[V_\beta(t_1),V_\alpha(t_3)]V_\beta(t_2) \rho] \nonumber \\
 & -
 c_\alpha^*(t-t_3) c_\beta(t_1-t_2)\ [V_\alpha(t),V_\beta(t_2) \rho [V_\beta(t_1),V_\alpha(t_3)]] \nonumber \\
 & +
 c_\alpha(t-t_3) c_\beta(t_1-t_2)\ [V_\alpha(t),[V_\beta(t_1),[V_\beta(t_2),V_\alpha(t_3)]\rho]]
 \Big\} + \text{ h.c.} \nonumber
\end{align}
Transforming these expressions back to the Schr\"odinger picture amounts to adding the Hamiltonian generator
$\mathcal{L}^{(0)}\rho = -\ii{} [H_\mathrm{S}, \rho]$ to the equation of motion \eqref{eq.EOM} and shifting back in time by $t$ the system operators in \eqref{eq.L2} and \eqref{eq.L4}, e.g.
$V_\alpha(t_1) \rightarrow  V_\alpha(t_1-t)$.

Decomposing the time evolution of the system operators onto the set of system Bohr frequencies $\omega_{ij} = E_i - E_j$ as 
\begin{equation} \label{eq.system_bohr_operator}
    V_\alpha (t) = \sum_\omega  e^{-\ii{} \omega t}\ V_\alpha (\omega)
                 = \sum_\omega  e^{-\ii{} \omega t}
                 \sum_{\substack{ij \\ E_i - E_j = \omega}}
                 \ket{j}\bra{j} V_\alpha \ket{i}\bra{i}
\end{equation}
allows us to group all time dependent terms into the spectral functions 
\begin{equation}
\label{eq.Gamma}
\Gamma_\alpha(\omega_1) = \int_0^t \dd{t_1} e^{\ii \omega_1 (t-t_1)} c_\alpha(t-t_1)
\end{equation}
\begin{align}
\label{eq.R1}
R^{(1)}_{\alpha\beta}(\omega_1,\omega_2,\omega_3) &= 
\int_0^t\dd{t_1}\int_0^{t_1}\dd{t_2}\int_0^{t_2}\dd{t_3}
e^{\ii \omega_1 (t-t_1) + \ii \omega_2 (t-t_2) + \ii \omega_3 (t-t_3)}
c_\alpha(t-t_2)c_\beta(t_1-t_3)  \\
\label{eq.R2}
R^{(2)}_{\alpha\beta}(\omega_1,\omega_2,\omega_3) &= 
\int_0^t\dd{t_1}\int_0^{t_1}\dd{t_2}\int_0^{t_2}\dd{t_3}
e^{\ii \omega_1 (t-t_1) + \ii \omega_2 (t-t_2) + \ii \omega_3 (t-t_3)}
c_\alpha^*(t-t_2)c_\beta(t_1-t_3) \\
\label{eq.R3}
R^{(3)}_{\alpha\beta}(\omega_1,\omega_2,\omega_3) &= 
\int_0^t\dd{t_1}\int_0^{t_1}\dd{t_2}\int_0^{t_2}\dd{t_3} 
e^{\ii \omega_1 (t-t_1) + \ii \omega_2 (t-t_2) + \ii \omega_3 (t-t_3)}
c_\alpha(t-t_3)c_\beta(t_1-t_2)  \\
\label{eq.R4}
R^{(4)}_{\alpha\beta}(\omega_1,\omega_2,\omega_3) &= 
\int_0^t\dd{t_1}\int_0^{t_1}\dd{t_2}\int_0^{t_2}\dd{t_3} 
e^{\ii \omega_1 (t-t_1) + \ii \omega_2 (t-t_2) + \ii \omega_3 (t-t_3)}
c_\alpha^*(t-t_3)c_\beta(t_1-t_2)
\end{align}
which describe the response of the bath(s) in frequency space due to its interaction with specific system transitions.
A change of integration variables to $\tau_k=t-t_k$ ($k=1,2,3$) reveals that the spectral functions depend on  time $t$ only via the upper limit of integration. We will neglect this transient time dependence and focus on the asymptotic limit of the dynamics at $t\rightarrow +\infty$.
This introduces some caveats regarding divergences that may arise in the thermodynamic limit for ohmic or subohmic spectral densities \cite{crowder2024invalidation}.
For now, we assume that the asymptotic limit of \eqref{eq.L4} is well behaved.
Later, we will restrict ourselves to a specific BCF that prevents such divergencies from arising. 

The spectral decomposition of system operators allows us to write the generators as
\begin{equation} \label{eq.L2_omega}
    \mathcal{L}^{(2)} \rho = - \sum_\alpha \sum_{\omega_0\omega_1}\Gamma_{\alpha}(\omega_1) [V_\alpha (\omega_0), V_\alpha (\omega_1) \rho ] + \mathrm{h.c.}
\end{equation}

\begin{align} \label{eq.L4_omega}
    \mathcal{L}^{(4)}{\rho} = \sum_{\alpha\beta}  \sum_{\omega_0\dots\omega_3} \Big\{
 & +
 R^{(1)}_{\alpha\beta}(\omega_1,\omega_2,\omega_3)\ [V_\alpha(\omega_0),[V_\beta(\omega_1),V_\alpha(\omega_2)]V_\beta(\omega_3) \rho ] \\
 & -
 R^{(2)}_{\alpha\beta}(\omega_1,\omega_2,\omega_3)\ [V_\alpha(\omega_0),V_\beta(\omega_3) \rho [V_\beta(\omega_1),V_\alpha(\omega_2)]] \nonumber \\
 & +
 R^{(3)}_{\alpha\beta}(\omega_1,\omega_2,\omega_3)\ [V_\alpha(\omega_0),[V_\beta(\omega_1),V_\alpha(\omega_3)]V_\beta(\omega_2) \rho] \nonumber \\
 & -
 R^{(4)}_{\alpha\beta}(\omega_1,\omega_2,\omega_3)\ [V_\alpha(\omega_0),V_\beta(\omega_2) \rho [V_\beta(\omega_1),V_\alpha(\omega_3)]] \nonumber \\
 & +
 R^{(3)}_{\alpha\beta}(\omega_1,\omega_2,\omega_3)\ [V_\alpha(\omega_0),[V_\beta(\omega_1),[V_\beta(\omega_2),V_\alpha(\omega_3)]\rho]]
 \Big\} + \text{ h.c.} \nonumber
\end{align}
We notice that each term appearing in
$\mathcal{L}^{(k)}$
would lead to oscillations at a characteristic frequency $\sum_i\omega_i$ (with $i=0,\dots,k-1$) in the interaction picture, based on \eqref{eq.system_bohr_operator}.
These terms can be neglected if they oscillate at a much faster rate than the system-bath relaxation timescale, meaning that only terms satisfying $\sum_i\omega_i \approx 0$ contribute significantly to the relaxation dynamics.
This is commonly referred to as secular approximation (SA), or rotating wave approximation in the context of quantum optics \cite{breuerpetruccionebook}.

If the eigenvalues of the system Hamiltonian are non-degenerate, the SA decouples the dynamics of populations and coherences, thus allowing to study population relaxation by considering only the smaller block $\mathcal{L}_{nn,ii}$ of the generators.
Molecular spin systems often exhibit degenerate or near-degenerate electronic states, thus invalidating the SA and requiring to account for the coupling between spin populations and coherences, mediated by the spin-phonon coupling.
Even in the case in which these states are not exactly degenerate, care needs to be taken to ensure that their dynamics is much faster than the relevant relaxation timescale.
In order to avoid these problems, we proceed without invoking the SA for now.

The next step towards efficient numerical implementation of a fourth order QME involves developing the commutators in \eqref{eq.L2_omega} and \eqref{eq.L4_omega}, and grouping the resulting terms according to the number of system operators acting on each side of the density matrix $\rho$.
For ease of reading, we introduce the shorthand notation $k_\alpha := V_{\alpha}(\omega_k)$.
After expanding the commutators, we obtain
\begin{equation} \label{eq.L2_expanded}
    \mathcal{L}^{(2)} \rho = - \sum_\alpha \sum_{\omega_0\omega_1}\Gamma_{\alpha}(\omega_1)
    \big(
    0_\alpha 1_\alpha \rho - 1_\alpha \rho 0_\alpha 
    \big)
    + \mathrm{h.c.}
\end{equation}

\begin{align} \label{eq.L4_expanded}
    \mathcal{L}^{(4)}{\rho} = \sum_{\alpha\beta} & \sum_{\omega_0\dots\omega_3} \Big\{
  \\ 
 & + R^{(1)}_{\alpha\beta}(\omega_1,\omega_2,\omega_3)\
 \big(
      0_\alpha 1_\beta 2_\alpha 3_\beta \rho
    - 0_\alpha 2_\alpha 1_\beta 3_\beta \rho
    - 1_\beta 2_\alpha 3_\beta \rho 0_\alpha
    + 2_\alpha 1_\beta 3_\beta \rho 0_\alpha
 \big) \nonumber \\
 & - R^{(2)}_{\alpha\beta}(\omega_1,\omega_2,\omega_3)\
 \big(
      0_\alpha 3_\beta \rho 1_\beta 2_\alpha
    - 0_\alpha 3_\beta \rho 2_\alpha 1_\beta
    - 3_\beta \rho 1_\beta 2_\alpha 0_\alpha
    + 3_\beta \rho 2_\alpha 1_\beta 0_\alpha
 \big) \nonumber \\
 & + R^{(3)}_{\alpha\beta}(\omega_1,\omega_2,\omega_3)\
 \big(
      \cancel{ 0_\alpha 1_\beta 3_\alpha 2_\beta \rho }
    - 0_\alpha 3_\alpha 1_\beta 2_\beta \rho
    - \cancel{ 1_\beta 3_\alpha 2_\beta \rho 0_\alpha }
    + 3_\alpha 1_\beta 2_\beta \rho 0_\alpha
 \big) \nonumber \\
 & - R^{(4)}_{\alpha\beta}(\omega_1,\omega_2,\omega_3)\
 \big(
      0_\alpha 2_\beta \rho 1_\beta 3_\alpha
    - 0_\alpha 2_\beta \rho 3_\alpha 1_\beta
    - 2_\beta \rho 1_\beta 3_\alpha 0_\alpha
    + 2_\beta \rho 3_\alpha 1_\beta 0_\alpha
 \big) \nonumber \\
 & + R^{(3)}_{\alpha\beta}(\omega_1,\omega_2,\omega_3)\
 \big(
      0_\alpha 1_\beta 2_\beta 3_\alpha \rho
    - \cancel{ 0_\alpha 1_\beta 3_\alpha 2_\beta \rho }
    - 0_\alpha 2_\beta 3_\alpha \rho 1_\beta
    + 0_\alpha 3_\alpha 2_\beta \rho 1_\beta \nonumber \\
& \phantom{ + R^{(3)}_{\alpha\beta}(\omega_1,\omega_2,\omega_3)}
    - 1_\beta 2_\beta 3_\alpha \rho 0_\alpha
    + \cancel{ 1_\beta 3_\alpha 2_\beta \rho 0_\alpha }
    + 2_\beta 3_\alpha \rho 1_\beta 0_\alpha
    - 3_\alpha 2_\beta \rho 1_\beta 0_\alpha
 \big) \Big\} + \text{ h.c.} \nonumber
\end{align}

The second order generator $\mathcal{L}^{(2)}$ is already in a convenient form for evaluating relaxation rates, however, the fourth order generator $\mathcal{L}^{(4)}$ still requires further algebraic manipulations.
Before grouping the terms based on the number of system operators acting on each side of the density matrix, we observe that the lines corresponding to $R^{(2)}_{\alpha\beta}$ and $R^{(4)}_{\alpha\beta}$ contain terms of the form $V\rho VVV$, whereas all the other lines in \eqref{eq.L4_expanded} contain terms of the form $VVV\rho V$. We replace lines 2 and 4 with their h.c. in order to work only with terms of the latter kind, i.e. $VVV\rho V$.  
This can be done without loss of generality due to the hermiticity of $\rho$ and its time derivative,  here made evident by the fact that we express the generator as $\mathcal{L}\rho = \mathcal{R}\rho + \mathrm{h.c.}$
Moreover, we note that $V_\alpha(\omega)^\dagger=V_\alpha(-\omega)$, which allows us to replace lines 2 and 4 
with
\begin{align}
 & - R^{(2)}_{\alpha\beta}(-\omega_1,-\omega_2,-\omega_3)^*\
 \big(
      2_\alpha 1_\beta \rho 3_\beta 0_\alpha
    - 1_\beta 2_\alpha \rho 3_\beta 0_\alpha
    - 0_\alpha 2_\alpha 1_\beta \rho 3_\beta 
    + 0_\alpha 1_\beta 2_\alpha \rho 3_\beta
 \big) \nonumber \\
 & - R^{(4)}_{\alpha\beta}(-\omega_1,-\omega_2,-\omega_3)^*\
 \big(
      3_\alpha 1_\beta \rho 2_\beta 0_\alpha
    - 1_\beta 3_\alpha \rho 2_\beta 0_\alpha
    - 0_\alpha 3_\alpha 1_\beta \rho 2_\beta
    + 0_\alpha 1_\beta 3_\alpha \rho 2_\beta
 \big) \nonumber
\end{align}
upon relabelling the Bohr frequencies $\omega_k \rightarrow -\omega_k$ in the sum over $\omega_0\dots\omega_3$.

Collecting all the spectral functions of terms with the same operator part and renaming the Bohr frequencies, we obtain
\begin{align} \label{eq.L4_collected}
    \mathcal{L}^{(4)} & {\rho}  = \sum_{\alpha\beta}\sum_{\omega_0\dots\omega_3} \Big\{ \\ 
 & + 0_\alpha 1_\beta 2_\alpha 3_\beta \rho\ \phantom{\big[}
     R^{(1)}_{\alpha\beta}(\omega_1,\omega_2,\omega_3)
     \nonumber \\
 & - 0_\alpha 2_\alpha 1_\beta 3_\beta \rho\ 
     \big[
     R^{(1)}_{\alpha\beta}(\omega_1,\omega_2,\omega_3)
   + R^{(3)}_{\alpha\beta}(\omega_1,\omega_3,\omega_2)
    \big] \nonumber \\
 & + 0_\alpha 1_\beta 2_\beta 3_\alpha \rho\ \phantom{\big[}
     R^{(3)}_{\alpha\beta}(\omega_1,\omega_2,\omega_3)
     \nonumber \\
 & - 1_\beta 2_\alpha 3_\beta \rho 0_\alpha\ \phantom{\big[}
     R^{(1)}_{\alpha\beta}(\omega_1,\omega_2,\omega_3)
     \nonumber \\
 & + 2_\alpha 1_\beta 3_\beta \rho 0_\alpha\ 
     \big[
     R^{(1)}_{\alpha\beta}(\omega_1,\omega_2,\omega_3)
   + R^{(3)}_{\alpha\beta}(\omega_1,\omega_3,\omega_2)
    \big] \nonumber \\
 & - 0_\alpha 2_\beta 3_\alpha \rho 1_\beta\ 
     \big[
     R^{(3)}_{\alpha\beta}(\omega_1,\omega_2,\omega_3)
   + R^{(2)}_{\alpha\beta}(-\omega_2,-\omega_3,-\omega_1)^*
   + R^{(4)}_{\alpha\beta}(-\omega_2,-\omega_1,-\omega_3)^*
    \big] \nonumber \\
 & + 0_\alpha 3_\alpha 2_\beta \rho 1_\beta\ 
     \big[
     R^{(3)}_{\alpha\beta}(\omega_1,\omega_2,\omega_3)
   + R^{(2)}_{\alpha\beta}(-\omega_2,-\omega_3,-\omega_1)^*
   + R^{(4)}_{\alpha\beta}(-\omega_2,-\omega_1,-\omega_3)^*
    \big] \nonumber \\
 & - 1_\beta 2_\beta 3_\alpha \rho 0_\alpha\ \phantom{\big[}
     R^{(3)}_{\alpha\beta}(\omega_1,\omega_2,\omega_3)
     \nonumber \\
 & + 2_\beta 3_\alpha \rho 1_\beta 0_\alpha\ 
     \big[
     R^{(3)}_{\alpha\beta}(\omega_1,\omega_2,\omega_3)
   + R^{(2)}_{\alpha\beta}(-\omega_2,-\omega_3,-\omega_1)^*
   + R^{(4)}_{\alpha\beta}(-\omega_2,-\omega_1,-\omega_3)^*
    \big] \nonumber \\
 & - 3_\alpha 2_\beta \rho 1_\beta 0_\alpha\ 
     \big[
     R^{(3)}_{\alpha\beta}(\omega_1,\omega_2,\omega_3)
   + R^{(2)}_{\alpha\beta}(-\omega_2,-\omega_3,-\omega_1)^*
   + R^{(4)}_{\alpha\beta}(-\omega_2,-\omega_1,-\omega_3)^*
    \big]
    \Big\} + \text{ h.c.} \nonumber
\end{align}

Defining two additional spectral functions
\begin{align}
\label{eq.S1}
S^{(1)}_{\alpha\beta}(\omega_1,\omega_2,\omega_3) 
  &= R^{(1)}_{\alpha\beta}(\omega_1,\omega_2,\omega_3)
   + R^{(3)}_{\alpha\beta}(\omega_1,\omega_3,\omega_2) \\
\label{eq.S2}
S^{(2)}_{\alpha\beta}(\omega_1,\omega_2,\omega_3) 
  &= R^{(3)}_{\alpha\beta}(\omega_1,\omega_2,\omega_3)
   + R^{(2)}_{\alpha\beta}(-\omega_2,-\omega_3,-\omega_1)^*
   + R^{(4)}_{\alpha\beta}(-\omega_2,-\omega_1,-\omega_3)^*
\end{align}
allows us to rewrite \eqref{eq.L4_collected} in a more compact form as
\begin{align} \label{eq.L4_commutator}
    \mathcal{L}^{(4)} {\rho}  = \sum_{\alpha\beta}\sum_{\omega_0\dots\omega_3} \Big\{ 
 & + R^{(1)}_{\alpha\beta}(\omega_1,\omega_2,\omega_3)\ [0_\alpha, 1_\beta 2_\alpha 3_\beta \rho] \\
 & - S^{(1)}_{\alpha\beta}(\omega_1,\omega_2,\omega_3)\ [0_\alpha, 2_\alpha 1_\beta 3_\beta \rho] \nonumber \\
 & + R^{(3)}_{\alpha\beta}(\omega_1,\omega_2,\omega_3)\ [0_\alpha, 1_\beta 2_\beta 3_\alpha \rho] \nonumber \\
 & - S^{(2)}_{\alpha\beta}(\omega_1,\omega_2,\omega_3)\ [0_\alpha, 2_\beta 3_\alpha \rho 1_\beta] \nonumber \\
 & + S^{(2)}_{\alpha\beta}(\omega_1,\omega_2,\omega_3)\ [0_\alpha, 3_\alpha 2_\beta \rho 1_\beta]
    \Big\} + \text{ h.c.} \nonumber
\end{align}
We note that each line in \eqref{eq.L4_commutator} conserves the trace of $\rho$ separately.
The first three lines take the form of a Redfield equation \eqref{eq.L2_expanded} if we replace
$\Gamma_{\alpha}(\omega_1) 1_\alpha$
with
\begin{equation}
\sum_{\beta} \sum_{\omega_2\omega_3} \left(
  - R^{(1)}_{\alpha\beta}(\omega_1,\omega_2,\omega_3)\ 1_\beta 2_\alpha 3_\beta
  + S^{(1)}_{\alpha\beta}(\omega_1,\omega_2,\omega_3)\ 2_\alpha 1_\beta 3_\beta
  - R^{(3)}_{\alpha\beta}(\omega_1,\omega_2,\omega_3)\ 1_\beta 2_\beta 3_\alpha \right) \nonumber
\end{equation}
which can also be written as
\begin{equation}
-\sum_{\beta} \sum_{\omega_2\omega_3} \left( 
     R^{(1)}_{\alpha\beta}(\omega_1,\omega_2,\omega_3)\ [1_\beta, 2_\alpha] 3_\beta
   + R^{(3)}_{\alpha\beta}(\omega_1,\omega_2,\omega_3)\ [1_\beta 2_\beta, 3_\alpha]
   \right) \nonumber    
\end{equation}
We should refrain from assigning any physical interpretation to this particular grouping of terms. Although it may be tempting to interpret this term as describing fourth order ``corrections'' to single phonon processes, this fourth order Redfield-like operator can induce in principle completely different transitions to those described by $1_\alpha$.
Two-phonon population relaxation processes are described by terms of the kind $VV \rho VV$, which arise from the last two lines of \eqref{eq.L4_commutator}.

We can now evaluate the matrix elements of the generator $\mathcal{L}_{nm,ij}$, representing the complex rate of change of the coherence $\rho_{nm}$ due to its coupling to the coherence $\rho_{ij}$.
First, we note that expressing the generator as $\mathcal{L}\rho = \mathcal{R}\rho + \mathrm{h.c.}$ as we have done so far, translates into the following structure of its matrix elements
$\mathcal{L}_{nm,ij} = \mathcal{R}_{nm,ij} + \mathcal{R}^*_{mn,ji}$.
Secondly, we observe that by construction \eqref{eq.system_bohr_operator}, the only non-zero matrix elements of $V_\alpha(\omega)$ are those between states separated by an energy $\omega$.
Conversely, this means that a given matrix element  $\bra{i} V_\alpha (\omega) \ket{j}$ can be non-zero only if $\omega=\omega_{ji}$.
This observation allows us to convert the sums over Bohr frequencies in \eqref{eq.L2_expanded} and \eqref{eq.L4_expanded} to sums over energy eigenstates.
We obtain
\begin{equation} \label{eq.L2_matrix_el}
    \mathcal{R}^{(2)}_{nm,ij} = \sum_{\alpha}
    \Big\{
    - \sum_a \Gamma_{\alpha}(\omega_{ia}) \V{\alpha}{na} \V{\alpha}{ai} \delta_{jm}
    + \Gamma_{\alpha}(\omega_{in}) \V{\alpha}{ni} \V{\alpha}{jm} 
    \Big\}
\end{equation}
\begin{align} \label{eq.L4_matrix_el}
    \mathcal{R}^{(4)}_{nm,ij} = & \sum_{\alpha\beta} \sum_{ab} \Big\{ \\
 & + \sum_{c} R^{(1)}_{\alpha\beta}(\omega_{ba},\omega_{cb},\omega_{ic})\ 
     \V{\alpha}{na} \V{\beta}{ab} \V{\alpha}{bc} \V{\beta}{ci} \delta_{jm}
   - R^{(1)}_{\alpha\beta}(\omega_{an},\omega_{ba},\omega_{ib})\ 
     \V{\beta}{na} \V{\alpha}{ab} \V{\beta}{bi} \V{\alpha}{jm} \nonumber \\
 & - \sum_{c} S^{(1)}_{\alpha\beta}(\omega_{cb},\omega_{ba},\omega_{ic})\ 
     \V{\alpha}{na} \V{\alpha}{ab} \V{\beta}{bc} \V{\beta}{ci} \delta_{jm}
   + S^{(1)}_{\alpha\beta}(\omega_{ba},\omega_{an},\omega_{ib})\ 
     \V{\alpha}{na} \V{\beta}{ab} \V{\beta}{bi} \V{\alpha}{jm} \nonumber \\
 & + \sum_{c} R^{(3)}_{\alpha\beta}(\omega_{ba},\omega_{cb},\omega_{ic})\  
     \V{\alpha}{na} \V{\beta}{ab} \V{\beta}{bc} \V{\alpha}{ci} \delta_{jm}
   - R^{(3)}_{\alpha\beta}(\omega_{an},\omega_{ba},\omega_{ib})\ 
     \V{\beta}{na} \V{\beta}{ab} \V{\alpha}{bi} \V{\alpha}{jm} \nonumber \\
 & - S^{(2)}_{\alpha\beta}(\omega_{mj},\omega_{ba},\omega_{ib})\ 
     \V{\alpha}{na} \V{\beta}{ab} \V{\alpha}{bi} \V{\beta}{jm}
   + S^{(2)}_{\alpha\beta}(\omega_{bj},\omega_{an},\omega_{ia})\ 
     \V{\beta}{na} \V{\alpha}{ai} \V{\beta}{jb} \V{\alpha}{bm} \nonumber \\
 & + S^{(2)}_{\alpha\beta}(\omega_{mj},\omega_{ib},\omega_{ba})\ 
     \V{\alpha}{na} \V{\alpha}{ab} \V{\beta}{bi} \V{\beta}{jm}
   - S^{(2)}_{\alpha\beta}(\omega_{bj},\omega_{ia},\omega_{an})\
     \V{\alpha}{na} \V{\beta}{ai} \V{\beta}{jb} \V{\alpha}{bm} \Big\} \nonumber
\end{align}

Invoking the SA results in exactly the same expressions for $\mathcal{R}_{nm,ij}$ provided that the secular condition $\omega_{nm} = \omega_{ij}$ is satisfied, otherwise $\mathcal{R}_{nm,ij}=0$. This condition becomes $E_n = E_i$ for the terms involving the Kronecker delta $\delta_{jm}$ in  \eqref{eq.L2_matrix_el} and \eqref{eq.L4_matrix_el}.
In other words, the secular generator only couples coherences that correspond to the same Bohr frequency.


\section{Spectrum of the Liouvillian}

\begin{figure*}[h!]
    \centering
    \includegraphics[width=\fullwidth]{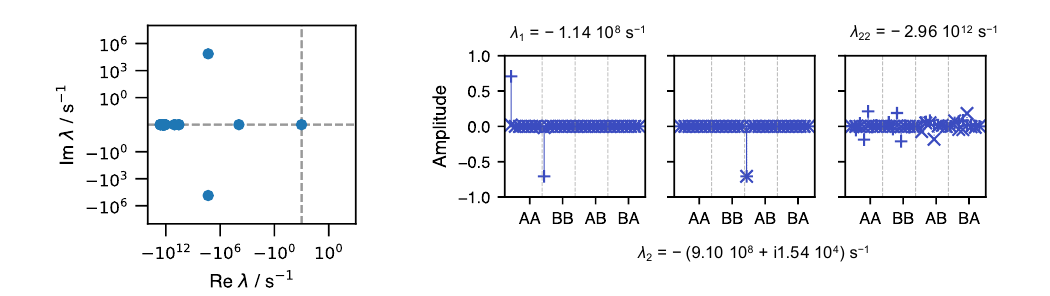}
    \caption{Liouvillian eigenvalues and eigenvectors at $T = 100$~K.
    Left: Eigenvalues of the secular TCL4 generator $\lambda_k$. Grey dashed lines correspond to the region  $|\mathrm{Re}\lambda_k|,\ |\mathrm{Im}\lambda_k| < 10^{-3}\ \mathrm{s}^{-1}$.
    Right: Amplitudes of right eigenvectors of the secular TCL4 generator (real: $+$; imaginary: $\times$) corresponding to population transfer within the ground doublet ($\lambda_1$), decay of coherence within the ground doublet ($\lambda_2$), and mixed evolution of populations and coherences (here shown only for the mode exhibiting strongest mixing, $\lambda_{22}$). Labels A and B refer respectively to spin subspaces formed by states with $\langle J_z \rangle < 0$ and $\langle J_z \rangle > 0$, corresponding to the two sides of the energy barrier plotted in \fref{f:energylevels}.}
    \label{f:liouv_spectrum}
\end{figure*}

In order to confirm the separation between population and coherence dynamics, we analyse the spectrum and composition of the eigenvectors of the Liouvillian superoperator. 
\fref{f:liouv_spectrum} shows an example at $T=100$~K. 
The spectrum is typical of metastable systems, with few eigenvalues with magnitude much smaller than the rest, representing the slow metastable dynamics.
There are three eigenvalues with smallest real part: $\lambda_1$ and $\lambda_2 = \lambda_3^*$. 
The respective eigenvectors are also shown in \fref{f:liouv_spectrum}. These only have nonzero elements on populations and coherences respectively, thus showing that the slow metastable dynamics does not mix population and coherences  (see caption for details).
In order to see non-secular mixing, we need to look at much faster dynamics, like the one associated with the eigenvalue $\lambda_{22}$, whose eigenvector is also shown in \fref{f:liouv_spectrum}.

\section{Perturbative estimate of the slow relaxation timescale}

Metastability is characterised by the presence of one (or more) relaxation timescale $\tau_1$ which is much slower than the typical timescale of the system dynamics.
These timescales are related to the eigenvalues of the liouvillian $\mathcal{L}$
\begin{align}
\mathcal{L} R_k &= \lambda_k R_k \\
L_k^\dagger \mathcal{L} &= \lambda_k L_k^\dagger
\end{align}
where $R_k$ and $L_k$ denote the right and left eigenmatrices of $\mathcal{L}$.
The existence of a steady state $R_0$ implies $\lambda_0 = 0 $, whereas conservation of probability implies $L_0 = \id$.
Moreover, it is possible to show under general conditions that the eigenvalues $\lambda_k \neq 0$ all have negative real part and, unless they are real, they come in conjugate pairs $\lambda_k$ and $\lambda_k^*$ in order to preserve the hermiticity of the density matrix.
If the system is metastable, there is a clear separation between fast and slow dynamics $\mathrm{Re }\lambda_k \ll \mathrm{Re }\lambda_1 < 0$, where we have dubbed the slow eigenvalue  $\lambda_1$ (but in general there could be more than one).

In order to obtain the metastable relaxation timescale $\tau_1 = - 1/\mathrm{Re}\lambda_1$ one typically diagonalises the liouvillian $\mathcal{L}$.
This is not straightforward in the case in which the metastable timescale is vanishingly slower than the other fast relaxation processes.
Care needs to be taken to ensure that the numerical precision at which the diagonalisation is carried out is sufficient to resolve the difference between $\lambda_1$ and $\lambda_0=0$.
In practice, this means carrying out the calculations at sufficient floating point precision, which is often quad precision for typical molecular magnets at temperatures of a few tens of degrees above absolute zero.
This comes with a significant increase in computational cost.

Another strategy is to use non-hermitian perturbation theory to obtain a perturbative expression for $\lambda_1$, that avoids diagonalising a metastable generator altogether.
First, we need to identify a sensible perturbation parameter.
We partition the liouvillian into the sum of an ``uncoupled'' liouvillian describing thermalisation on either side of the energy barrier, and a residual liouvillian accounting for transitions across the energy barrier
\begin{equation}
    \mathcal{L} = \mathcal{D} + \mathcal{V}
\end{equation}
In the absence of $\mathcal{V}$, the liouvillian has two independent steady states corresponding to thermal states with support on either side of the energy barrier, i.e.
\begin{align}
    R_{A,0} &= \primedsum{m}{} p_m \ket{m}\bra{m} \\
    R_{B,0} &= \primedsum{m}{} p_{\bar{m}} \ket{\bar{m}}\bra{\bar{m}}
\end{align}
where the prime symbol indicates that the sum is carried out only on states on one side of the energy barrier.
Any initial state that has populations on both sides of the barrier results in a steady state given by a convex combination of $R_{A,0}$ and $R_{B,0}$.
Both of these steady states satisfy 
$\mathcal{D}R_{A,0} = \mathcal{D}R_{B,0} = 0$.
When the cross-term $\mathcal{V}$ is introduced, this degeneracy is removed, giving rise to a unique steady state with $\lambda_0 = 0$ and a metastable eigenvalue $\lambda_1 < 0$, whose distance from 0 is controlled by the operator norm of $\mathcal{V}$.
In the following, we provide perturbative expressions to estimate $\lambda_1$ based on our knowledge of the uncoupled steady states.

We define $\mathcal{D}$ by requiring that its only non-zero matrix elements are
\begin{align}
    & \mathcal{D}_{nn,mm} = \mathcal{L}_{nn,mm} \qquad (n \neq m)
        \label{e.D.pop1} \\
    & \mathcal{D}_{\bar{n}\bar{n},\bar{m}\bar{m}} = \mathcal{L}_{\bar{n}\bar{n},\bar{m}\bar{m}}
        \qquad (n \neq m) \label{e.D.pop2} \\
    & \mathcal{D}_{nn,nn} = - \primedsum{m (\neq n)}{} \mathcal{D}_{mm,nn} \label{e.D.pop3} \\
    & \mathcal{D}_{\bar{n}\bar{n},\bar{n}\bar{n}}
        = - \primedsum{m (\neq n)}{} \mathcal{D}_{\bar{m}\bar{m},\bar{n}\bar{n}}
        \label{e.D.pop4} \\
    & \mathcal{D}_{n\bar{n},n\bar{n}}
        = \frac{1}{2}\left(\mathcal{D}_{nn,nn}+\mathcal{D}_{\bar{n}\bar{n},\bar{n}\bar{n}}\right)
        + \ii{}\ \mathrm{Im } \mathcal{L}_{n\bar{n},n\bar{n}} \label{e.D.coh1} \\
    & \mathcal{D}_{\bar{n}n,\bar{n}n} = \mathcal{D}_{n\bar{n},n\bar{n}}^* \label{e.D.coh2}
\end{align}
Since we are already operating within the secular subspace, we do not need to define the action of $\mathcal{D}$ on nonsecular terms involving faster coherences such as $\ket{n}\bra{m}$ and $\ket{n}\bra{\bar{m}}$ with $n \neq m$.
\eqref{e.D.pop1} and \eqref{e.D.pop2} ensure that $\mathcal{D}$ accounts for all population transfer on either side of the barrier,
whereas \eqref{e.D.pop3} and \eqref{e.D.pop4} separately enforce population conservation on either side.
The coherence terms \eqref{e.D.coh1} and \eqref{e.D.coh2} are a direct consequence of requesting that $\mathcal{D}$ is of Lindblad form.
This assumption ensures positivity of the dynamics and allows for a more numerically stable diagonalisation of $\mathcal{D}$.
We note that the population block of $\mathcal{D}$ can be unambiguously partitioned into two parts $\mathcal{D}_A$ and $\mathcal{D}_B$, each one acting on either side of the energy barrier.
These rate matrices do not describe a metastable system (since metastability is introduced by $\mathcal{V}$), therefore we can obtain their spectra without worrying about numerical precision. 

The perturbation is then defined by the remaining part of the liouvillian not captured by the uncoupled Lindblad generator, $\mathcal{V} = \mathcal{L} - \mathcal{D}$.
This includes both cross-barrier population transfer (together with population conservation conditions arising from it) and population-coherence coupling.

Denoting the steady states on either side of the barrier by $\rho_A = R_{A,0}$ and $\rho_B = R_{B,0}$, and the 
identity operators on either side of the barrier $\id_A = L_{A,0}$ and $\id_B = L_{B,0}$, we define the coefficients
\begin{align}
    a &= \mathrm{Tr}\big[ L_{B,0}^\dagger \mathcal{V}(\rho_A) \big] = \mathrm{Tr}_B \mathcal{V}(\rho_A) \\
    b &= \mathrm{Tr}\big[ L_{A,0}^\dagger \mathcal{V}(\rho_B) \big] = \mathrm{Tr}_A \mathcal{V}(\rho_B)
\end{align}
Introducing the states
\begin{align}
    \Psi &= \rho_A - \rho_B \\
    \Phi &= \frac{a}{a+b} L_{A,0} - \frac{b}{a+b} L_{B,0}
\end{align}
we are finally able to write down a perturbation theory estimate of the slow relaxation eigenvalue, to second order in the cross-barrier rates
\begin{equation}
    \lambda_1 \approx -(a+b) - \sum_{\lambda_k \neq 0}
 \mathrm{Tr}\big[ \Phi^\dagger \mathcal{V}(R_k) \big]
 \mathrm{Tr}\big[ L_k^\dagger \mathcal{V}(\Psi) \big] / \lambda_{k}
\end{equation}

\section{Pad\'e decomposition of the vibrational environment}
\subsection{Phonon lineshape}
We describe the lineshape of a phonon at energy $\Omega$ and relaxation rate $\gamma$ as\cite{Garg1985}
\begin{equation} \label{e:lineshape}
    J(\omega) = \frac{p \omega}{ \left[(\omega-\Omega)^2 + \gamma^2 \right] \left[(\omega+\Omega)^2 + \gamma^2 \right]}
\end{equation}
where $p = 2\pi \Omega \gamma / \arctan\left(\Omega/\gamma\right)$ is a normalisation constant such that $J(\omega)$ is normalised to one on the positive frequency axis.  
This can also be expressed as the (normalised) antisymmetric combination of two Lorentzian functions with half width at half maximum $\gamma$, centered at $\Omega$ and $-\Omega$.
The antisymmetric Lorentzian lineshape is physically motivated, since it corresponds to the effective spectral density of a damped Brownian oscillator \cite{Garg1985} experiencing a force due to friction proportional to $\gamma$.
The physical origin of this damping force can be traced back to anharmonic terms in the expansion of the lattice potential, which introduce couplings between normal modes. 
In principle, this damping rate is energy and temperature dependent.
However, the ab initio long-time relaxation dynamics of molecular spins is not much affected by the microscopic model of phonon lineshape \cite{Nabi2023}.
For this reason, we assume a fixed phonon linewidth across the whole range of phonon energies and temperatures.
This represents the only phenomenological parameter of our model.
An analysis of the robustness of our results can be found in a later section of the \si{}.

\subsection{Exponential decomposition of the BCF}

The effect of the phonon bath on the reduced dynamics of electronic degrees of freedom can be condensed into the bath correlation function (BCF)
\begin{equation}
    c_\alpha (t) = \int_{-\infty}^\infty \dd{\omega}\  f_\alpha (\omega) \left( n(\omega) +1 \right)  e^{-\ii \omega t}.
\end{equation}
This can be expanded as a sum of complex exponentials with amplitudes  $A_{p\alpha}$ and (complex) decay rates $B_{p\alpha}$ by making use of a Pad\'e approximation for the thermal phonon number $n(\omega)$ appearing in the integrand\cite{Hu2010}.

Other approximation schemes have been developed, both in the time and frequency domain\cite{Takahashi2024}, including methods tailored to capture the dynamics at low temperature, where the larger number of poles required to capture the behaviour of the BCF can significantly limit the efficiency of this strategy\cite{Cui2019}.
In our case, we find that rates converge after $n_\mathrm{P}=24$.
This can be seen in figures

\begin{align}
\label{e:exponential_BCF}
c_\alpha(t) & = 2\pi \ii\ \theta_\alpha\ \left[ \bar{n}(\omega_\alpha - \ii \gamma_\alpha) + 1 \right] e^{-\ii(\omega_\alpha-\ii\gamma_\alpha)t} \\
 & + 2\pi \ii\ \theta_\alpha\ \bar{n}(\omega_\alpha + \ii \gamma_\alpha)\ e^{\ii(\omega_\alpha+\ii\gamma_\alpha)t}
\nonumber \\
 &+ 2\pi \ii\ \sum_{p = 1}^{P-2} \frac{\eta_p}{\beta} J_\alpha\left(\ii\frac{\xi_p}{\beta}\right) e^{-\frac{\xi_p}{\beta} t} \nonumber
\end{align}

\begin{figure}[t!]
    \centering
    \includegraphics[width=\linewidth]{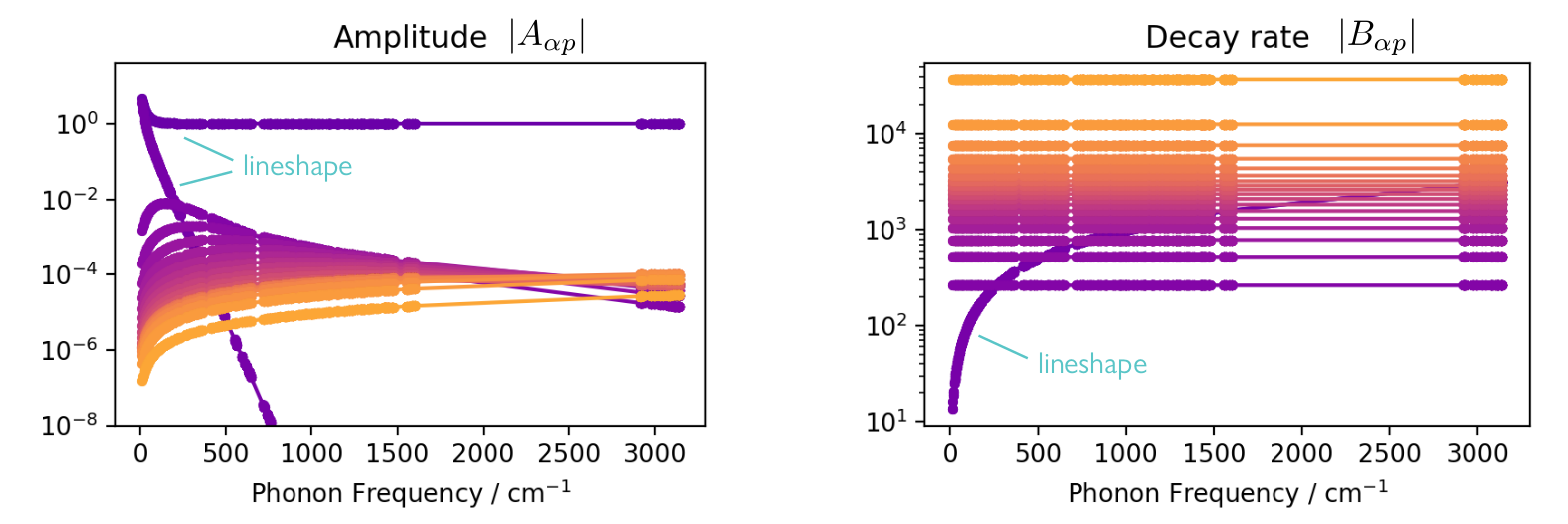}
    \caption{Modulus of the complex amplitudes and decay rates entering the Pad\`e exponential decomposition of the BCF, Eq. \eqref{e:exponential_BCF}.}
    \label{f:poles}
\end{figure}

\subsection{Pole decomposition of the relaxation tensors}

The last step towards a numerical implementation of \eqref{eq.L2_matrix_el} and \eqref{eq.L4_matrix_el} is calculating the spectral functions \eqref{eq.Gamma} to \eqref{eq.R4}.
For now, we assume that the BCFs can be expressed as a linear combination of $P$ complex exponentials with complex coefficients
\begin{equation}
\label{eq.BCF_exp}
    c_\alpha (t) = \sum_{p=1}^P \ampli{\alpha}{p}  e^{-\decay{\alpha}{p}t}
    \mathrm{\quad with \quad } \mathrm{Re}\decay{\alpha}{p} > 0
\end{equation}
This expression is valid for positive time arguments only.
If $t<0$, the BCF can be found from \eqref{eq.BCF_exp} using the 
$ c_\alpha (t) = c^*_\alpha (-t)$.
This allows us to analytically evaluate all spectral functions as algebraic expressions by substituting \eqref{eq.BCF_exp} into \eqref{eq.Gamma} to \eqref{eq.R4} and carrying out the exponential integrals.
Introducing the tensors
\begin{align}
    \label{eq.tensor_Gamma}
   \Gamma_{\alpha p}^{ij}  & = \frac{1}{\decay{\alpha}{p}-\ii\omega_{ij}} \\
    \label{eq.tensor_GammaTilde}
   \widetilde{\Gamma}_{\alpha p}^{ijkl}  & = \frac{1}{\decay{\alpha}{p}-\ii(\omega_{ij}+\omega_{kl})} \\
    \label{eq.tensor_Delta}
   \Delta_{\alpha p, \beta q}^{ij}  & = \frac{1}{\decay{\alpha}{p}+\decay{\beta}{q}-\ii\omega_{ij}}
\end{align}
the spectral functions in \eqref{eq.L2_matrix_el} can be expressed as 
$\Gamma_{\alpha}(\omega_{ij}) = \sum_p \ampli{\alpha}{p}\Gamma_{\alpha p}^{ij}$, while the ones in \eqref{eq.L4_matrix_el} end up taking the form
\begin{align} \label{eq.L4_tensors}
 &R^{(1)}_{\alpha\beta}(\omega_{ba},\omega_{cb},\omega_{ic})
    = \sum_{pq} \ampli{\alpha}{p} \ampli{\beta}{q}
    \Gamma_{\alpha p}^{ia} \Gamma_{\beta q}^{ic} \Delta_{\alpha p, \beta q}^{ib}\ 
 & &R^{(1)}_{\alpha\beta}(\omega_{an},\omega_{ba},\omega_{ib})
    = \sum_{pq} \ampli{\alpha}{p} \ampli{\beta}{q} 
    \Gamma_{\alpha p}^{in}\Gamma_{\beta q}^{ib}\Delta_{\alpha p, \beta q}^{ia} \nonumber \\
 &S^{(1)}_{\alpha\beta}(\omega_{cb},\omega_{ba},\omega_{ic}) 
    = \sum_{pq} \ampli{\alpha}{p} \ampli{\beta}{q} 
    \Gamma_{\alpha p}^{ia} \Gamma_{\beta q}^{ic} \Gamma_{\alpha p}^{ba}\ 
 & &S^{(1)}_{\alpha\beta}(\omega_{ba},\omega_{an},\omega_{ib})
    = \sum_{pq} \ampli{\alpha}{p} \ampli{\beta}{q} 
    \Gamma_{\alpha p}^{in} \Gamma_{\beta q}^{ib} \Gamma_{\alpha p}^{an} \nonumber \\
 &R^{(3)}_{\alpha\beta}(\omega_{ba},\omega_{cb},\omega_{ic})   
    = \sum_{pq} \ampli{\alpha}{p} \ampli{\beta}{q}
    \Gamma_{\alpha p}^{ia} \Gamma_{\alpha p}^{ic} \Delta_{\alpha p, \beta q}^{ib} 
 & & R^{(3)}_{\alpha\beta}(\omega_{an},\omega_{ba},\omega_{ib})
    = \sum_{pq} \ampli{\alpha}{p} \ampli{\beta}{q}
    \Gamma_{\alpha p}^{in} \Gamma_{\alpha p}^{ib} \Delta_{\alpha p, \beta q}^{ia} \nonumber
\end{align}
\begin{align}
 &S^{(2)}_{\alpha\beta}(\omega_{mj},\omega_{ba},\omega_{ib})  
    = \sum_{pq} \ampli{\alpha}{p} \ampli{\beta}{q}
    \Gamma_{\alpha p}^{ib} \widetilde{\Gamma}_{\alpha p}^{maij} \Delta_{\alpha p, \beta q}^{ia}
    + \sum_{pq} \ampli{\alpha}{p} \ampli{\beta}{q}^*
    \Gamma_{\alpha p}^{ib} \widetilde{\Gamma}_{\alpha p}^{maij} {\Gamma_{\beta q}^{jm}}^*
    \nonumber \\
 &S^{(2)}_{\alpha\beta}(\omega_{bj},\omega_{an},\omega_{ia})
    = \sum_{pq} \ampli{\alpha}{p} \ampli{\beta}{q}
    \Gamma_{\alpha p}^{ia} \widetilde{\Gamma}_{\alpha p}^{bnij} \Delta_{\alpha p, \beta q}^{in}
    + \sum_{pq} \ampli{\alpha}{p} \ampli{\beta}{q}^*
    \Gamma_{\alpha p}^{ia} \widetilde{\Gamma}_{\alpha p}^{bnij} {\Gamma_{\beta q}^{jb}}^*    \nonumber \\ 
 &S^{(2)}_{\alpha\beta}(\omega_{mj},\omega_{ib},\omega_{ba})  
     = \sum_{pq} \ampli{\alpha}{p} \ampli{\beta}{q}
    \Gamma_{\alpha p}^{ba} \widetilde{\Gamma}_{\alpha p}^{maij} \Delta_{\alpha p, \beta q}^{ia}
    + \sum_{pq} \ampli{\alpha}{p} \ampli{\beta}{q}^*
    \Gamma_{\alpha p}^{ba} \widetilde{\Gamma}_{\alpha p}^{maij} {\Gamma_{\beta q}^{jm}}^*
    \nonumber \\
 &S^{(2)}_{\alpha\beta}(\omega_{bj},\omega_{ia},\omega_{an})
    = \sum_{pq} \ampli{\alpha}{p} \ampli{\beta}{q}
    \Gamma_{\alpha p}^{an} \widetilde{\Gamma}_{\alpha p}^{bnij} \Delta_{\alpha p, \beta q}^{in}
    + \sum_{pq} \ampli{\alpha}{p} \ampli{\beta}{q}^*
    \Gamma_{\alpha p}^{an} \widetilde{\Gamma}_{\alpha p}^{bnij} {\Gamma_{\beta q}^{jb}}^*
    \nonumber 
\end{align}
We note that the spectral tensors on the right can be obtained from the ones on the left by
renaming the system indices
$(a,b,c) \to (n,a,b)$ for the terms
$R^{(1)}_{\alpha\beta}$, $S^{(1)}_{\alpha\beta}$, $R^{(3)}_{\alpha\beta}$, and
$(a,b,m) \to (n,a,b)$ for the terms
$S^{(2)}_{\alpha\beta}$.

Putting everything back together, we can express $\mathcal{R}^{(4)}_{nm,ij}$ as the sum of the following fourteen terms
\begin{align}
\mathcal{A}^{(1)}_{nm,ij} = 
& + \sum_{\alpha\beta}\sum_{pq}\sum_{abc}
    \ampli{\alpha}{p} \ampli{\beta}{q}
    \Gamma_{\alpha p}^{ia} \Gamma_{\beta q}^{ic} \Delta_{\alpha p, \beta q}^{ib}\ 
    \V{\alpha}{na} \V{\beta}{ab} \V{\alpha}{bc} \V{\beta}{ci} \delta_{jm} \\
\mathcal{A}^{(2)}_{nm,ij} = 
& - \sum_{\alpha\beta}\sum_{pq}\sum_{ab}
    \ampli{\alpha}{p} \ampli{\beta}{q} 
    \Gamma_{\alpha p}^{in}\Gamma_{\beta q}^{ib}\Delta_{\alpha p, \beta q}^{ia}\  
    \V{\beta}{na} \V{\alpha}{ab} \V{\beta}{bi} \V{\alpha}{jm} \\
\mathcal{A}^{(3)}_{nm,ij} = 
& - \sum_{\alpha\beta}\sum_{pq}\sum_{abc}
    \ampli{\alpha}{p} \ampli{\beta}{q} 
    \Gamma_{\alpha p}^{ia} \Gamma_{\beta q}^{ic} \Gamma_{\alpha p}^{ba}\ 
    \V{\alpha}{na} \V{\alpha}{ab} \V{\beta}{bc} \V{\beta}{ci} \delta_{jm} \\
\mathcal{A}^{(4)}_{nm,ij} = 
& + \sum_{\alpha\beta}\sum_{pq}\sum_{ab}
    \ampli{\alpha}{p} \ampli{\beta}{q} 
    \Gamma_{\alpha p}^{in} \Gamma_{\beta q}^{ib} \Gamma_{\alpha p}^{an}\ 
    \V{\alpha}{na} \V{\beta}{ab} \V{\beta}{bi} \V{\alpha}{jm} \\
\mathcal{A}^{(5)}_{nm,ij} = 
& + \sum_{\alpha\beta}\sum_{pq}\sum_{abc}
    \ampli{\alpha}{p} \ampli{\beta}{q}
    \Gamma_{\alpha p}^{ia} \Gamma_{\alpha p}^{ic} \Delta_{\alpha p, \beta q}^{ib}\ 
    \V{\alpha}{na} \V{\beta}{ab} \V{\beta}{bc} \V{\alpha}{ci} \delta_{jm} \\
\mathcal{A}^{(6)}_{nm,ij} = 
& - \sum_{\alpha\beta}\sum_{pq}\sum_{ab}
    \ampli{\alpha}{p} \ampli{\beta}{q}
    \Gamma_{\alpha p}^{in} \Gamma_{\alpha p}^{ib} \Delta_{\alpha p, \beta q}^{ia} 
    \V{\beta}{na} \V{\beta}{ab} \V{\alpha}{bi} \V{\alpha}{jm} \\
\mathcal{A}^{(7)}_{nm,ij} = 
& - \sum_{\alpha\beta}\sum_{pq}\sum_{ab}
    \ampli{\alpha}{p} \ampli{\beta}{q}
    \Gamma_{\alpha p}^{ib} \widetilde{\Gamma}_{\alpha p}^{maij}
    \Delta_{\alpha p, \beta q}^{ia}
    \V{\alpha}{na} \V{\beta}{ab} \V{\alpha}{bi} \V{\beta}{jm} \\
\mathcal{A}^{(8)}_{nm,ij} = 
& + \sum_{\alpha\beta}\sum_{pq}\sum_{ab}
    \ampli{\alpha}{p} \ampli{\beta}{q}
    \Gamma_{\alpha p}^{ia} \widetilde{\Gamma}_{\alpha p}^{bnij} 
    \Delta_{\alpha p, \beta q}^{in}
    \V{\beta}{na} \V{\alpha}{ai} \V{\beta}{jb} \V{\alpha}{bm} \\
\mathcal{A}^{(9)}_{nm,ij} = 
& + \sum_{\alpha\beta}\sum_{pq}\sum_{ab}
    \ampli{\alpha}{p} \ampli{\beta}{q}
    \Gamma_{\alpha p}^{ba} \widetilde{\Gamma}_{\alpha p}^{maij} 
    \Delta_{\alpha p, \beta q}^{ia}     
    \V{\alpha}{na} \V{\alpha}{ab} \V{\beta}{bi} \V{\beta}{jm} \\
\mathcal{A}^{(10)}_{nm,ij} = 
& - \sum_{\alpha\beta}\sum_{pq}\sum_{ab}
    \ampli{\alpha}{p} \ampli{\beta}{q}
    \Gamma_{\alpha p}^{an} \widetilde{\Gamma}_{\alpha p}^{bnij} 
    \Delta_{\alpha p, \beta q}^{in}
    \V{\alpha}{na} \V{\beta}{ai} \V{\beta}{jb} \V{\alpha}{bm} \\
\mathcal{A}^{(11)}_{nm,ij} = 
& - \sum_{\alpha\beta}\sum_{pq}\sum_{ab}
    \ampli{\alpha}{p} \ampli{\beta}{q}^*
    \Gamma_{\alpha p}^{ib} \widetilde{\Gamma}_{\alpha p}^{maij}
    {\Gamma_{\beta q}^{jm}}^*
    \V{\alpha}{na} \V{\beta}{ab} \V{\alpha}{bi} \V{\beta}{jm} \\
\mathcal{A}^{(12)}_{nm,ij} = 
& + \sum_{\alpha\beta}\sum_{pq}\sum_{ab}
    \ampli{\alpha}{p} \ampli{\beta}{q}^*
    \Gamma_{\alpha p}^{ia} \widetilde{\Gamma}_{\alpha p}^{bnij} 
    {\Gamma_{\beta q}^{jb}}^*
    \V{\beta}{na} \V{\alpha}{ai} \V{\beta}{jb} \V{\alpha}{bm} \\
\mathcal{A}^{(13)}_{nm,ij} = 
& + \sum_{\alpha\beta}\sum_{pq}\sum_{ab}
    \ampli{\alpha}{p} \ampli{\beta}{q}^*
    \Gamma_{\alpha p}^{ba} \widetilde{\Gamma}_{\alpha p}^{maij}
    {\Gamma_{\beta q}^{jm}}^*
    \V{\alpha}{na} \V{\alpha}{ab} \V{\beta}{bi} \V{\beta}{jm} \\
\mathcal{A}^{(14)}_{nm,ij} = 
& - \sum_{\alpha\beta}\sum_{pq}\sum_{ab}
    \ampli{\alpha}{p} \ampli{\beta}{q}^*
    \Gamma_{\alpha p}^{an} \widetilde{\Gamma}_{\alpha p}^{bnij} 
    {\Gamma_{\beta q}^{jb}}^*
    \V{\alpha}{na} \V{\beta}{ai} \V{\beta}{jb} \V{\alpha}{bm}
\end{align}
in the same order as they appear in \eqref{eq.L2_matrix_el}.
Note that the last eight equations correspond to the last two lines of \eqref{eq.L2_matrix_el},
where the $S^{(2)}_{\alpha\beta}$ terms were split into their irreducible and reducible components, respectively containing ``two-phonon-like'' spectral tensors $\Delta$ or only containing ``one-phonon-like'' spectral tensors $\Gamma$ and $\widetilde{\Gamma}$.

\subsection{Efficient contraction of the relaxation tensors}

The pole decomposition of the phonon correlation functions allow to express the terms appearing in the fourth-order generator $\mathcal{A}_{nm,ij}^{(\kappa)}$ with $\kappa=1,\dots,14$ as tensor contractions.
The efficiency with which these can be calculated strongly depends on the order in which sums over poles, modes and states are performed.
We use the Python package \texttt{opt\_einsum} to determine the optimal order of contractions, and compare these with the optimal \texttt{einsum} contraction provided by \texttt{numpy}.
We find that the dynamical programming scheme implemented in \texttt{opt\_einsum} gives the best results, leading to savings of up to $10^8$ flops for some terms.

Moreover, we observe that the two-phonon tensor $\Delta^{ij}_{p \alpha, q\beta}$ contains the same energy denominators that appear in the one-phonon tensor $\Gamma^{ij}_{p\alpha}$, representing resonance conditions between phonon energies and gaps between the system's energies.
We can simplify the numerical implementation by imposing a hard cutoff on this resonance condition.
We set to zero all entries of one-phonon tensor $\Gamma_{p\alpha}^{ij}$ that do not satisfy
\begin{equation} \label{e:sparse_condition}
   | \omega_{ij} - \mathrm{Im } B_{p\alpha} | < K \mathrm{Re } B_{p\alpha}. 
\end{equation}
The compression ratio is determined by the constant $K$.
For the poles coming from the lineshape, Eq. \eqref{e:sparse_condition} takes the form
\begin{equation}
    |\omega_{ij} - \omega_\alpha| < K \gamma_\alpha
\end{equation}
whereas for thermal poles it becomes
\begin{equation}
    |\omega_{ij}| < K B_p
\end{equation}
For $K=2$, this allows to disregard 99\% of the terms, leading to significant computational savings in the implementation of the fourth-order generator.

\begin{figure}[h!]
    \centering
    \includegraphics[width=.45\linewidth]{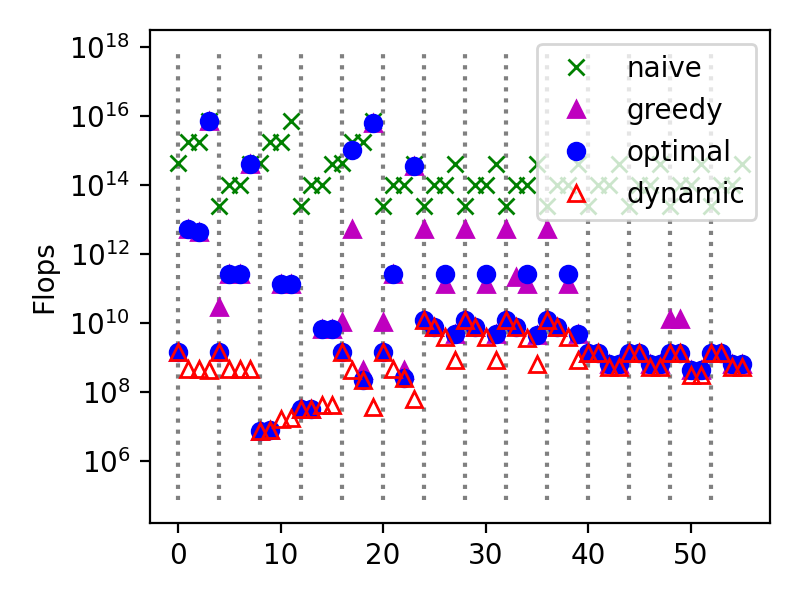}
    \includegraphics[width=.45\linewidth]{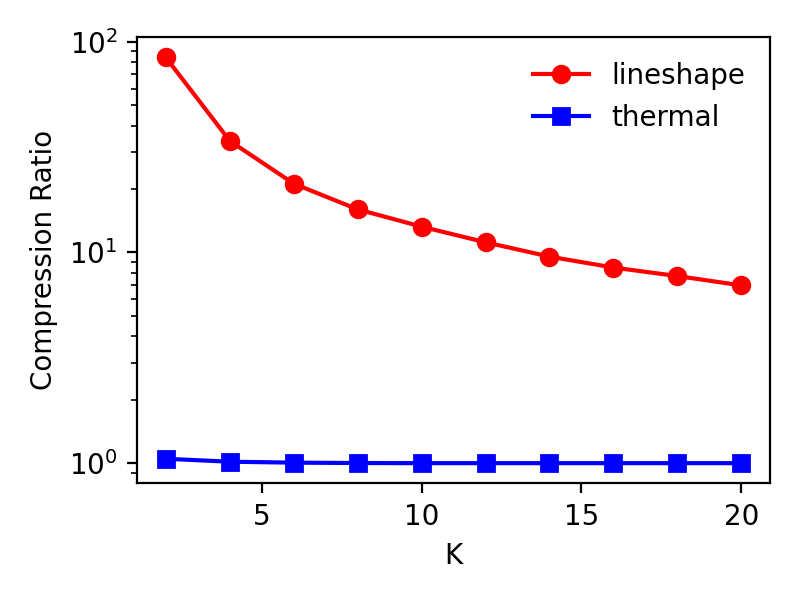}
    \caption{{\bf Left:} number of operations for each tensor contraction for TCL4 using different contraction paths available in \texttt{opt\_einsum}.
    The contributions to $\mathcal{A}^{(\kappa)}_{nm,ij}$ with $\kappa=1,\dots,14$ arising from lineshape poles ($p,q<2$), 
    thermal poles ($p,q \geq 2$), and mixed linehape-thermal terms are shown separately,
    with vertical dashed lines separating contributions coming from different values of $\kappa$.  
    {\bf Right:} Compression ratio for sparse implementation of one-phonon tensor $\Gamma_{p\alpha}^{ij}$ as a function of the threshold $K$ in Eq. \eqref{e:sparse_condition}.
    Contribution from thermal poles and lineshape poles are shown separately.}
    \label{f:efficient_implementation}
\end{figure}

\section{Convergence of the numerical parameters} \label{s:convergence}

\begin{figure*}[h!]
    \centering
    \includegraphics[width=\fullwidth]{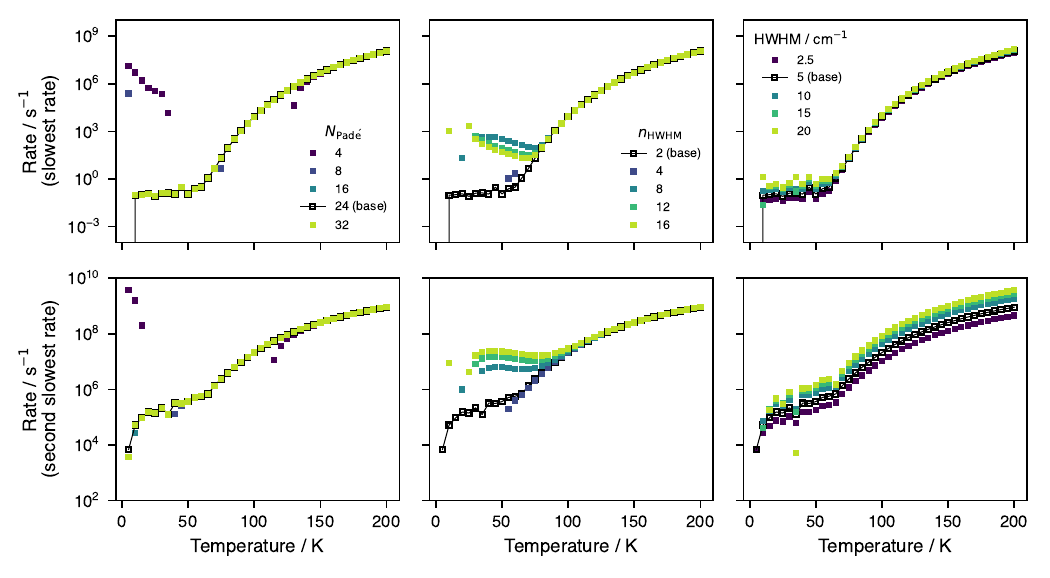}
    \caption{Convergence of the two slowest relaxation rates of the secular TCL4 generator, $-\mathrm{Re}\lambda_1$ (top) and $-\mathrm{Re}\lambda_2$ (bottom), as a function of temperature. Each column varies one parameter: number of Pad\'e poles $P$ (left), resonance cutoff $K$ in units of the phonon HWHM (centre), and phonon HWHM $\gamma$ (right). The reference calculation ($P=24$, $K=2$, $\gamma=5$~cm$^{-1}$, black open squares) is the one used in the main text.}
    \label{sf:convergence}
\end{figure*}

\begin{figure*}[h!]
    \centering
    \includegraphics[width=\fullwidth]{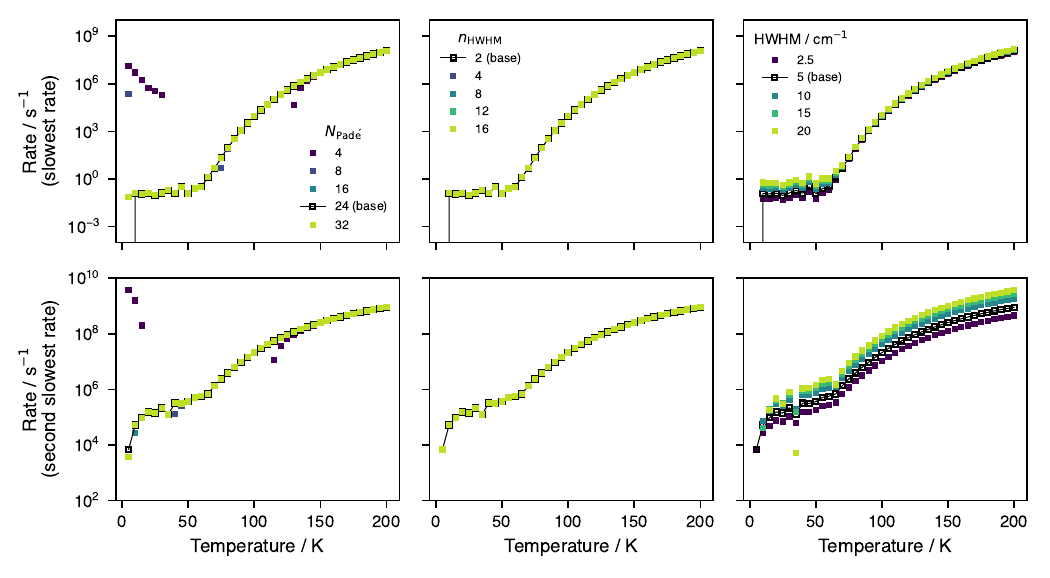}
    \caption{Same as \fref{sf:convergence}, but decoupling populations and coherences in the secular generator. Results for different $K$ are identical to the reference within numerical precision and overlap with it.}
    \label{sf:convergence_pp}
\end{figure*}

The relaxation rates reported in the main text depend on three numerical parameters: the number of Pad\'e poles $P$ used to expand the bath correlation function in \eref{e:bcf_exp}, the cutoff $K$ on the resonance condition of the one-phonon tensor $\Gamma_{p\alpha}^{ij}$ in \eref{e:sparse_condition}, and the phonon linewidth $\gamma$ of \eref{e:lineshape}.
In the figures below, these are labelled $N_\mathrm{Pad\acute{e}}$, $n_\mathrm{HWHM}$ and HWHM, respectively.
The reference calculation uses $P=24$, $K=2$ and $\gamma=5$~cm$^{-1}$.
We vary each parameter in turn, keeping the other two at their reference values, using $P=4,8,16,24,32$, $K=2,4,8,12,16$ and $\gamma=2.5,5,10,15,20$~cm$^{-1}$.
\fref{sf:convergence} shows the two slowest non-zero relaxation rates, $-\mathrm{Re}\lambda_1$ (magnetisation decay) and $-\mathrm{Re}\lambda_2$ (ground-doublet dephasing), obtained from the secular TCL4 generator as in \fref{f:sweep_rates}.
\fref{sf:convergence_pp} shows the same quantities when populations and coherences are decoupled, i.e. when all population-coherence blocks of the secular generator are set to zero before diagonalisation.
Data points for which the rate is not positive (numerically vanishing eigenvalue, or $\mathrm{Re}\lambda>0$) cannot be displayed on the logarithmic scale and are missing from the plots.

\paragraph{Pad\'e poles.}
The rates converge rapidly with $P$, and the number of poles required increases as the temperature decreases (left column of \fref{sf:convergence}).
The results for $P=24$ and $P=32$ agree to better than $10^{-5}$ (relative deviation) for both rates at all temperatures $T\geq15$~K, and to better than $1.2\times10^{-6}$ for $T\geq20$~K.
At $T=10$~K they differ by 3\% for $\lambda_1$ and 0.2\% for $\lambda_2$.
At $T=5$~K the slowest eigenvalue is below the numerical resolution of the diagonalisation, and the dephasing rate $-\mathrm{Re}\lambda_2$ differs by 47\% between $P=24$ and $P=32$.
Smaller numbers of poles are accurate only at higher temperature: $P=16$ reproduces the reference to within $10^{-3}$ for $T\geq30$~K, $P=8$ for $T\geq100$~K (deviation below $10^{-4}$), whereas $P=4$ is adequate only close to 200~K (deviations of 0.4\% for $\lambda_1$ and 0.2\% for $\lambda_2$ at 200~K, and 12\% and 5\% at 150~K).
Below these temperatures the small-$P$ expansions yield unphysical results, including eigenvalues with positive real part.
The residual deviations of order $10^{-11}$--$10^{-13}$ visible at high temperature in the relative errors reflect numerical noise.

\paragraph{Resonance cutoff.}
The population-coherence decoupled rates in \fref{sf:convergence_pp} are completely independent of $K$ within numerical precision.
Since the decoupled and coupled generators differ only by the population-coherence blocks, the dependence of the coupled rates on $K$ in \fref{sf:convergence} arises entirely from those blocks of $\mathcal{L}^{(4)}$.
The coupled rates are converged with respect to $K$ only at high temperature: for $T\geq100$~K the slowest rate changes by less than $4\times10^{-4}$, whereas the dephasing rate changes by up to 39\% at 100~K, by less than 1.2\% for $T\geq150$~K and by less than 0.14\% at 200~K.
At lower temperature, increasing $K$ above 2 changes the slowest rate by orders of magnitude and in several cases leads to unphysical eigenvalues with positive real part.
The slowest rates in this regime are more than twelve orders of magnitude smaller than the fastest ones, and are therefore extremely sensitive to errors in the population-coherence blocks of $\mathcal{L}^{(4)}$.
The decoupled calculation is not affected by this sensitivity, and the reference coupled calculation ($K=2$) agrees with it to within 5\% for $\lambda_1$ at $T\geq75$~K, and to within about 10\% for $45\leq T\leq70$~K (with isolated deviations of 20--30\% at 10 and 35~K), and to better than $2\times10^{-5}$ for $\lambda_2$, which is a pure coherence mode.
This is consistent with the absence of significant population-coherence mixing in the two slowest modes (\fref{f:sweep_popcoh_eig}), and justifies our choice of $K=2$.

\paragraph{Phonon linewidth.}
The linewidth $\gamma$ is the only phenomenological parameter of our model, and the rates are not converged with respect to it, but rather depend on it in a systematic way (right column of \fref{sf:convergence} and \fref{sf:convergence_pp}).
The temperature dependence of both rates is unchanged, and only their magnitude is affected.
In the Orbach regime ($T\geq100$~K) the magnetisation decay rate depends weakly on $\gamma$: increasing $\gamma$ from 2.5 to 20~cm$^{-1}$ changes $-\mathrm{Re}\lambda_1$ by $-20\%$ to $+30\%$ with respect to $\gamma=5$~cm$^{-1}$ at 200~K.
In the Raman regime ($T\leq60$~K), however, $-\mathrm{Re}\lambda_1$ increases approximately linearly with $\gamma$ (e.g. at 30~K it ranges from 0.06 to 0.56~s$^{-1}$ for $\gamma=2.5$ to 20~cm$^{-1}$).
The dephasing rate $-\mathrm{Re}\lambda_2$ is proportional to $\gamma$ to within 5\% at most temperatures $T\geq30$~K (with isolated larger deviations near 35~K and 65--75~K for the largest values of $\gamma$).
This is consistent with pure dephasing of the ground doublet being driven by the low-frequency tail of the phonon lineshape, which scales linearly with $\gamma$.
The absolute values of the Raman rate and of the dephasing rate quoted in the main text should therefore be understood as corresponding to $\gamma=5$~cm$^{-1}$.

\section{Impact of high-lying doublets} \label{s:exc_doublets}

The fourth-order generator $\mathcal{L}^{(4)}$ in \eref{e:L4} contains terms that involve system operators between all $D=8$ doublets.
These are expensive to evaluate, and in the main text we restrict the matrix elements $\mathcal{L}^{(4)}_{nm,ij}$ of the secular generator to the ground doublet, i.e. $n,m,i,j\in\{0_+,0_-\}$.
All excited doublets still contribute as virtual intermediate states of these matrix elements, and the TCL2 generator $\mathcal{L}^{(2)}$ is always evaluated for all doublets, so that Orbach processes through excited doublets are fully included.
In this section we assess the effect of this approximation by evaluating $\mathcal{L}^{(4)}_{nm,ij}$ for all secular matrix elements, including those involving high-lying doublets.
In both cases the diagonal elements of the electron-phonon coupling are neglected, as in the main text.

\begin{figure*}[h!]
    \centering
    \includegraphics[width=\halfwidth]{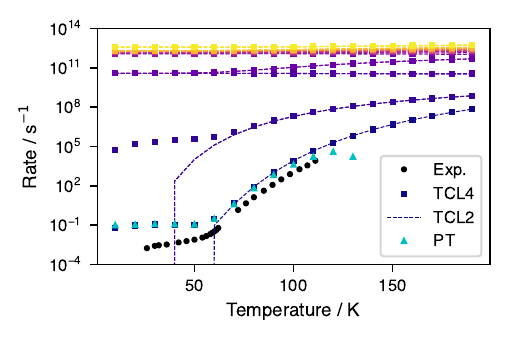}
    \hfill
    \includegraphics[width=\halfwidth]{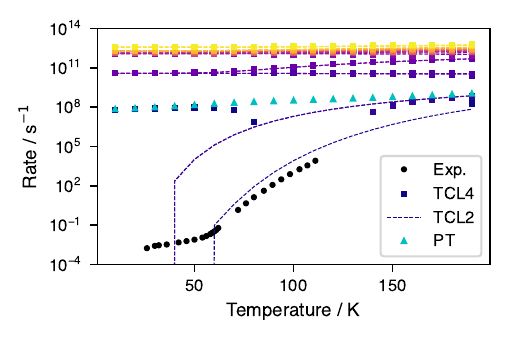}
    \caption{Relaxation rates as a function of temperature, as in \fref{f:sweep_rates}. {\bf Left:} $\mathcal{L}^{(4)}$ restricted to the ground doublet (as in the main text). {\bf Right:} $\mathcal{L}^{(4)}$ including all doublets. Eigenvalues with positive real part ($-\mathrm{Re}\lambda<0$) cannot be displayed on the logarithmic scale and are missing from the right panel.}
    \label{sf:exc_doublets}
\end{figure*}

\fref{sf:exc_doublets} compares the rates obtained in the two cases.
The rates of the fast relaxation modes are barely affected by the inclusion of the high-lying doublets in $\mathcal{L}^{(4)}$: the fastest rate changes by 1.5\% at 10~K and 7\% at 190~K, and the slowest of the fast modes by less than 5\% up to 60~K and by 20\% at 190~K.
This confirms that the fast processes are dominated by the one-phonon generator $\mathcal{L}^{(2)}$, as discussed in the main text.

The slow sector, on the other hand, changes dramatically.
When all doublets are included in $\mathcal{L}^{(4)}$, the Liouvillian acquires two or three eigenvalues with a large positive real part, of the order of $3\times10^8$~s$^{-1}$ for $T\leq 60$~K and up to $5\times10^8$~s$^{-1}$ at 150~K (a positive real part is found at all temperatures simulated except 190~K).
These eigenvalues are nearly independent of temperature below 60~K, and are ten orders of magnitude larger than the experimental relaxation rates in that range, so that they completely overshadow the physical slow dynamics.
The slowest relaxation modes of the ground doublet, which are well separated from the rest of the spectrum for ground-doublet $\mathcal{L}^{(4)}$ ,
can no longer be identified.
The perturbative estimate of the slowest rate (cyan triangles), which is built from the same generator, is correspondingly lifted to $10^8$~s$^{-1}$ at low temperature.
At 190~K, where all eigenvalues have negative real part, the slowest rate is a factor 2.7 larger than the ground-doublet result ($1.9\times10^8$ vs $7.1\times10^7$~s$^{-1}$) while the dephasing rate changes by only 12\% ($6.6\times10^8$ vs $7.4\times10^8$~s$^{-1}$).

As mentioned in the main text, the TCL4 generator is not guaranteed to preserve positivity, and the violation found here signals that the fourth-order terms that couple excited doublets are not under control for the present system.
Since the temperature dependence of these eigenvalues is flat below 100~K, we do not ascribe them to thermally activated processes.
We have not identified the specific contributions responsible for this behaviour, which would require a term-by-term analysis of $\mathcal{L}^{(4)}$ that is beyond the scope of this work.
For this reason, the calculations in the main text use the ground-doublet restriction of $\mathcal{L}^{(4)}$, for which all eigenvalues satisfy $\mathrm{Re}\lambda\le0$ at all temperatures.
We expect this restriction to be adequate for the quantities discussed in the main text: in the Raman regime ($T<60$~K) the excited doublets enter as virtual intermediate states of the ground-doublet matrix elements, which are retained, whereas at high temperature the Orbach mechanism is described by $\mathcal{L}^{(2)}$, which includes all doublets.
However, we cannot exclude that fourth-order processes involving real transitions between excited doublets have a quantitative effect on the high-temperature slow rates, as suggested by the factor 2.7 discrepancy found at 190~K.

\section{Impact of the Van Vleck corrections} \label{s:vv_impact}

Our end goal is to extract the slow relaxation and decoherence timescales from a generator expressed as a perturbative expansion 
$\mathcal{L}=\mathcal{L}^{(0)}+\mathcal{L}^{(2)}+\mathcal{L}^{(4)}+\dots$.
It is useful to ask if we can extract these slow rates from $\mathcal{L}$ by using an approximate scheme of the respective perturbative order.

Let us start by considering the eigenvalues and eigenmodes of the free generator $\mathcal{L}^{(0)}=-\ii [H_\mathrm{S},\cdot]$.
These are populations and coherences in the energy basis
\begin{equation}
\mathcal{L}^{(0)} \ket{m}\bra{n} =-\ii H_\mathrm{S} \ket{m}\bra{n} + \ii \ket{m}\bra{n} H_\mathrm{S} = -\ii (E_m-E_n) \ket{m}\bra{n}
\end{equation}
with eigenvalues $-\ii\omega_{mn} = -\ii(E_m-E_n)$.
The spectrum of $\mathcal{L}^{(0)}$ always exhibits a degenerate subspace at $\omega_{mn}=0$ spanned by populations in the energy eigenbasis $\ket{n}\bra{n}$ and coherences between any pair of degenerate states $\ket{m}\bra{n}$ with $\omega_{mn}=0$, if present.
Even if the degeneracy is only approximate $\omega_{mn}\approx 0$, we may still be able to 
 identify a slowly evolving subspace composed by populations and slow coherences (like the case of a Kramers system with well separated doublets in a weak magnetic field).
 
If the perturbation is not energy conserving  $[\mathcal{L}^{(0)},\mathcal{L}^{(k)}]\neq 0$, it will partially lift the degeneracy of the nearly degenerate subspace at $\omega_{nm}\approx 0$, giving rise to a set of eigenvalues close to zero, corresponding to the slow relaxation timescale.
If the perturbation is sufficiently small, we can expect the eigenvalues of $\mathcal{L}$ close to zero to be mainly determined by the effects of the perturbation on the nearly degenerate subspace at $\omega_{mn}\approx 0$.

To lowest order, we can project the generator onto the nearly degenerate subspace and diagonalise it only within that subspace.
This is a reasonable strategy when the blocks coupling slow and fast dynamics can be neglected, i.e. $\mathcal{L}_{nm,ij}\approx 0$ for $\omega_{nm}\approx 0$ and  $\omega_{ij}\not\approx 0$ (or vice versa).
If the system states were not (nearly) degenerate, this operation amounts to considering only the population submatrix $\mathcal{L}_{nn,ii}$ and neglecting population-coherence couplings $\mathcal{L}_{nn,ij}$ and $\mathcal{L}_{nm,ii}$ altogether.
This approximation is commonly done when calculating relaxation rates in single molecule magnets.
It should be stressed, however, that it is not granted in principle due to the presence of nearly degenerate systems states, which result in significant population-coherence mixing even for small population-coherence coupling.
It was recently shown that including these degenerate coherences can greatly impact the predicted slow relaxation timescale for $\mathcal{L}^{(2)}$, bringing theoretical predictions closer to relaxation rates measured in the lab \cite{lunghi2022oqs}.

This strategy can be refined to account perturbatively for the coupling between slow and fast subspaces. 
Following Van Vleck perturbation theory \cite{vanvleck1929, cohentannoudji, grifoni2010}
, we consider a unitary transformation $\mathcal{U}$ that decouples the slow and fast blocks of $\mathcal{L}$, and diagonalise the transformed generator $\mathcal{L}'=\mathcal{U}^\dagger\mathcal{L}\mathcal{U}$ in the slow subspace.
In general, finding this unitary transformation is not trivial. However,
since $\mathcal{L}$ is given as a perturbative series, we can expand $\mathcal{U}$ to the corresponding order in the system-bath coupling and set to zero the off-diagonal blocks of $\mathcal{L}'$ at each order independently.
Expanding $\mathcal{U}$ up to fourth order, the transformed generator in the slow block becomes 
\begin{align}
    \mathcal{L}'_{nm,ij} = -\ii\omega_{nm} \delta_{ni}\delta_{mj}
   & + \mathcal{L}^{(2)}_{nm,ij} + \mathcal{L}^{(4)}_{nm,ij} 
     + \frac{\ii}{2}  {\sum_{kl}}'
        \mathcal{L}^{(2)}_{nm,kl}
        \left(
        \frac{1}{\omega_{nm}-\omega_{kl}} +
        \frac{1}{\omega_{ij}-\omega_{kl}}
        \right)
        \mathcal{L}^{(2)}_{kl,ij}
\end{align}
where the primed sum is restricted to values of $\omega_{kl}$ outside of the nearly degenerate subspace $\omega_{ij}\approx\omega_{nm}\approx 0$. 
For exact degeneracy $\omega_{ij}=\omega_{nm}=0$, the Van Vleck correction reduces to \begin{equation} \label{eq.L4_nonsecular}
    \delta\mathcal{L}_{nm,ij}^{(4)} - \ii {\sum_{kl}}'
        \mathcal{L}^{(2)}_{nm,kl}
        \frac{1}{\omega_{kl}}
        \mathcal{L}^{(2)}_{kl,ij}
\end{equation}
Therefore, even within the SA, the dynamics at fourth order is influenced by the non-secular terms of the second-order generator.

\begin{figure*}[h!]
    \centering
    \includegraphics[width=\halfwidth]{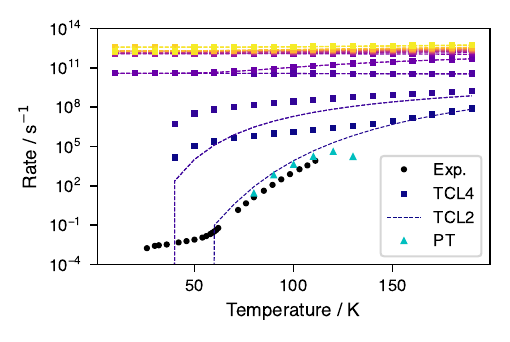}
    \hfill
    \includegraphics[width=\halfwidth]{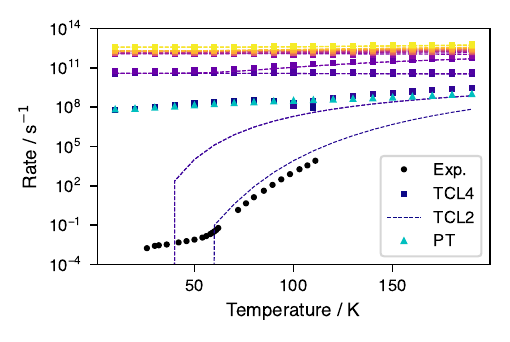}
    \caption{Relaxation rates as a function of temperature, as in \fref{f:sweep_rates}, including the Van Vleck correction \eqref{eq.L4_nonsecular} to the secular TCL4 generator. {\bf Left:} $\mathcal{L}^{(4)}$ restricted to the ground doublet. {\bf Right:} $\mathcal{L}^{(4)}$ including all doublets. Eigenvalues with positive real part ($\mathrm{Re}\lambda>0$) cannot be displayed on the logarithmic scale and are missing from the plots.}
    \label{sf:vv}
\end{figure*}

The rates in the main text are obtained by diagonalising the secular generator $\mathcal{L}^{(0)}+\mathcal{L}^{(2)}+\mathcal{L}^{(4)}$ in the slow subspace, without the non-secular correction of the Van Vleck perturbation theory discussed above.
Here we add to $\mathcal{L}^{(4)}_{nm,ij}$ the correction $\delta\mathcal{L}^{(4)}_{nm,ij}$ in \eqref{eq.L4_nonsecular}, which accounts for the coupling of the slow subspace to the non-secular coherences via $\mathcal{L}^{(2)}$.
This correction is of the same order in the system-bath coupling as $\mathcal{L}^{(4)}$, so that it is in principle required for a consistent fourth-order description of the slow dynamics.
\fref{sf:vv} shows the resulting rates for both ground-doublet and all-doublet $\mathcal{L}^{(4)}$ (compare with \fref{sf:exc_doublets}).
In the ground-doublet case the Van Vleck term is restricted to the same ground-doublet block as $\mathcal{L}^{(4)}$.

For the ground-doublet $\mathcal{L}^{(4)}$ (left panel), the Van Vleck correction has a dramatic effect at low and intermediate temperature.
Between 40 and 100~K it increases the slowest rate by a factor between $10^2$ and $10^6$, and the Raman plateau of the magnetisation decay rate at 20--60~K is replaced by a monotonically increasing rate that exceeds the experimental values by up to six orders of magnitude.
The dephasing rate is also increased by more than one order of magnitude between 40 and 100~K.
Below 40~K, three eigenvalues of the slow sector have positive real part, of the order of $+5\times10^7$~s$^{-1}$ at 10~K and $+1.6\times10^7$~s$^{-1}$ at 30~K for two of them, and $+3$--$5\times10^4$~s$^{-1}$ for the third.
At higher temperature, the correction becomes progressively less important: it modifies the slowest rate by only 10\% at 190~K, where the Orbach mechanism dominates, although the dephasing rate is still increased approximately by a factor 2.
When all doublets are included in $\mathcal{L}^{(4)}$ (right panel), the Van Vleck correction does not cure the instability found in the previous section: eigenvalues with positive real part are found at all temperatures simulated except 100 and 110~K, and the slow dynamics is again not identifiable.

These results show that, for the present system, the Van Vleck term is not a small correction to the secular TCL4 generator in the temperature range where two-phonon processes are relevant.
This is not surprising, since the slow rates are more than ten orders of magnitude smaller than the rates entering $\mathcal{L}^{(2)}$, and the slow eigenvalues are therefore sensitive to any fourth-order term that is not exactly compensated by a counter-term of the same order.
The same sensitivity was observed with respect to the cutoff $K$ in the previous sections.
We therefore interpret the large positive eigenvalues at low temperature as the signature of an incomplete cancellation, in a consistent fourth-order expansion, between the Van Vleck correction (built from products of second-order generators with non-secular intermediate states) and terms of $\mathcal{L}^{(4)}$ that are evaluated only approximately (for instance through the ground-doublet restriction and the resonance cutoff $K$).
A systematic investigation of these cancellations is left for future work.
In the main text we therefore report the rates of the secular TCL4 generator without the Van Vleck correction, which are stable at all temperatures, recover the experimental temperature dependence, and are consistent with the second-order result in the Orbach regime.

\end{document}